%% file: sample701.tex
\documentclass[twocolumn]{aastex701}
\usepackage{graphicx}
\usepackage{amsmath}	
\usepackage{color}
\usepackage{natbib}
\usepackage[dvipsnames]{xcolor}
\usepackage{longtable}
\usepackage{appendix}
\usepackage{booktabs,tabularx}
\usepackage{bm}
\usepackage[T1]{fontenc}
\usepackage{placeins}
\usepackage{needspace}
\usepackage{array}
\newcolumntype{L}[1]{>{\raggedright\arraybackslash}m{#1}}
\newcolumntype{C}[1]{>{\centering\arraybackslash}m{#1}}

\newcommand{\sdnote}[1]{\textbf{\textcolor{Mulberry}{[Suhail-Note: #1]}}}
\newcommand{\sdnotetwo}[1]{\textbf{\textcolor{Aquamarine}{[Suhail-Note2: #1]}}}

\newcommand{\highlightnum}[1]{\textbf{\textcolor{Apricot}{}}}
\newcommand{\kmsmpc}{${\rm km}\,{\rm s}^{-1}\,{\rm Mpc}^{-1}$}

\NewDocumentCommand{\companioncite}{o o m}{%
  {\hypersetup{citecolor=red}%
   \IfNoValueTF{#1}
     {\citet{#3}}
     {\IfNoValueTF{#2}
       {\citet[#1]{#3}}
       {\citet[#1][#2]{#3}}}}%
}

\NewDocumentCommand{\companioncitep}{o o m}{%
  {\hypersetup{citecolor=red}%
   \IfNoValueTF{#1}
     {\citep{#3}}
     {\IfNoValueTF{#2}
       {\citep[#1]{#3}}
       {\citep[#1][#2]{#3}}}}%
}

\begin{document}

\title{How Uncertain is $H_0$?: A blinded estimate from the Type Ia supernova distance ladder and consistency with the standard cosmological model}

\author[orcid=0000-0000-0000-0001]{Suhail Dhawan}
\affiliation{School of Physics \& Astronomy and Institute of Gravitational Wave Astronomy, University of Birmingham, UK}
\email[show]{s.dhawan@bham.ac.uk}  
\author[orcid=0000-0003-3939-7167]{Tomás Müller-Bravo}
\affiliation{School of Physics, Trinity College Dublin, The University of Dublin, Dublin 2, Ireland
}
\affiliation{Instituto de Ciencias Exactas y Naturales (ICEN), Universidad Arturo Prat, Chile
}
\email{t.e.muller-bravo@tcd.ie} 
\author[orcid=0000-0002-1296-6887]{Lluis Galbany}
\affiliation{Institute of Space Sciences (ICE-CSIC), Campus UAB, Carrer de Can Magrans, s/n, E-08193 Barcelona, Spain.}
\affiliation{Institut d'Estudis Espacials de Catalunya (IEEC), 08860 Castelldefels (Barcelona), Spain
}
\email{s.dhawan@bham.ac.uk}  
\author[0000-0002-4163-4996]{Ariel~Goobar}
\affiliation{The Oskar Klein Centre, Department of Physics, Stockholm University, Albanova University
Center, SE 106 91 Stockholm, Sweden}
\email{s.dhawan@bham.ac.uk}  
\author[orcid=0000-0003-3431-9135]{Wendy L. Freedman}
\affiliation{ Department of Astronomy \& Astrophysics, University of Chicago, 5640 South Ellis Avenue, Chicago, IL 60637, USA}
\affiliation{Kavli Institute for Cosmological Physics, University of Chicago, 5640 South Ellis Avenue, Chicago, IL 60637, USA}
\email{s.dhawan@bham.ac.uk}  
\author[orcid=0000-0000-0000-0001]{In Sung Jang}
\affiliation{ Department of Astronomy \& Astrophysics, University of Chicago, 5640 South Ellis Avenue, Chicago, IL 60637, USA}
\email{s.dhawan@bham.ac.uk}  
\author[orcid=0000-0001-6343-3362]{Alice Townsend}
\affiliation{School of Physics \& Astronomy and Institute of Gravitational Wave Astronomy, University of Birmingham, UK}
\email{a.townsend@bham.ac.uk}  
\author[orcid=0000-0001-5975-290X]{Joel Johansson}
\affiliation{The Oskar Klein Centre, Department of Physics, Stockholm University, Albanova University
Center, SE 106 91 Stockholm, Sweden}
\email{s.dhawan@bham.ac.uk}  
\author[orcid=0000-0002-1576-1676]{Barry F. Madore}
\affiliation{Carnegie Observatories, 813 Santa Barbara St., Pasadena, CA 91101}
\email{s.dhawan@bham.ac.uk}  
\author[orcid=0000-0002-8012-6978]{Brodie Popovic}
\affiliation{School of Physics and Astronomy, University of Southampton, Southampton, SO17 1BJ, UK }
\email{s.dhawan@bham.ac.uk} 
\author[orcid=0000-0002-8121-2560]{Mickael Rigault}
\affiliation{Universit\'e Lyon 1, CNRS, IP2I Lyon, UMR 5822, Villeurbanne, France }
\email{s.dhawan@bham.ac.uk} 
\author[orcid=0000-0002-6741-983X]{Matthew Grayling}
\affiliation{Institute of Astronomy and Kavli Institute for Cosmology, Madingley Road, Cambridge CB3 0HA, UK}
\email{s.dhawan@bham.ac.uk} 


\begin{abstract}
The luminosity of Type Ia supernovae (SNe Ia), anchored by primary distance indicators in host galaxies, is critical to the measurement of the Hubble Constant ($H_0$). Measuring $H_0$ and the corresponding uncertainty is crucial, given the persistent
discrepancy between several direct late-Universe measurements and the value inferred
from early-Universe measurements assuming the $\Lambda$CDM model.
We analyse multiple model frameworks, photometric calibrations, dust maps,
peculiar velocity models and samples in a self-consistent framework, blinded at the
TRGB and cosmology level, to assess how each choice shapes the inferred $H_0$.
We calibrate a sample of 153 SNe in the nearby Hubble flow with 27 SNe (in 23 host
galaxies) that have independent host galaxy distances using the tip of the red giant
branch (TRGB) from the companion paper \companioncite{Jang2026}.
For our fiducial inference we find
$H_0 = 68.65 \pm 0.98$ (stat) $\pm 1.21$ (sys, SN) $\pm 1.2$ (sys, TRGB)
\kmsmpc - in $0.6\sigma$ agreement
with the early universe inference.
The SN systematic term is the quadrature sum of RMS shifts across four pre-defined
categories of analysis variants.
The largest shifts ($\sim$ 1.5 to 2 \kmsmpc) arise in small subsamples split
by lightcurve width, color, survey, and SNooPy fits, and are comparable to their
statistical uncertainties.
These shifts are treated as terms within a systematic grouping.
Larger calibrator samples, with well-characterized selection functions and matched
photometric systems, are needed to confirm/refute a population dependence and to reach
1\% precision on $H_0$.
\end{abstract}

\section{Introduction}
The sound horizon at the redshift of decoupling ($z \sim 1100$) and the local distance ladder are absolute distance scales at opposite ends of the observable Universe. Comparing model-dependent cosmological predictions with local measurements provides a powerful test of the underlying cosmological model. The current standard model, $\Lambda$CDM, has worked extremely well in explaining early- and late-Universe data. However, the physical mechanism governing the dominant energy components, i.e. dark energy parametrized as the cosmological constant ($\Lambda$) and cold dark matter (CDM), are not very well understood. Hence, the aforesaid comparison between model predictions and direct observations is vital to understanding the limitations of the model and searching for a more fundamental prescription describing the universe. A key prediction that underpins such a comparison is the value of the present day expansion rate of the universe, i.e. the Hubble Constant ($H_0$).

The cosmic microwave background (CMB) observations from the \emph{Planck} satellite \citep{Planck2018}, under the assumption of the $\Lambda$CDM model, predict $H_0 = 67.4 \pm 0.5\,  {\rm km}\,{\rm s^{-1}}\,{\rm Mpc^{-1}}$. Observatories like the Atacama Cosmology Telescope \citep[ACT;][]{2024ApJ...962..113M} and the South Pole Telescope \citep[SPT;][]{camphuis2025spt3gd1cmbtemperature} find consistent results. Other measurements of the sound horizon from different physical probes, e.g. big bang nucleosynthesis (BBN), either by itself or in combination with baryon acoustic oscillations \citep{DESI_DR2_2025} find a comparable value (e.g. $H_0 = 68.52 \pm 0.52\, {\rm km}\,{\rm s^{-1}}\,{\rm Mpc^{-1}}$). Novel approaches to early-universe inference that are independent of the sound-horizon use standard rulers, e.g. matter-radiation equality \citep{Philcox2021,2026arXiv260221733L}. These studies find consistent $H_0$  with \emph{Planck}+$\Lambda$CDM, albeit with larger uncertainties.

At the local (low-redshift) end of the observable universe, measurements of $H_0$ typically rely on Type Ia supernovae (SNe~Ia) observed in the local Hubble flow ($0.02 \lesssim z \lesssim 0.1$),  calibrated using independent distance indicators in the host galaxies of nearby SNe~Ia. The redshift range of the local Hubble flow is chosen to minimize uncertainties due to peculiar velocities while remaining sufficiently low that the expansion is approximately linear, thereby reducing sensitivity to higher-order terms in the expansion of the scale factor, such as $q_0$ (the deceleration parameter) and $j_0$ (the cosmological jerk parameter). SNe~Ia, which are bright, thermonuclear explosions of a carbon-oxygen white dwarf \citep[see review by][and references therein]{Leibundgut2018}, are the leading choice for the Hubble-flow distance indicators, owing to their bright intrinsic luminosity and the small scatter in the peak luminosity \citep[$\sim 0.1 - 0.15$ mag;][]{Brout2022_PantheonPlus, 2025A&A...694A...1Rigault} after empirical corrections for lightcurve shape, color and host galaxy corrections are applied. 

To obtain $H_0$ from the SN~Ia distance ladder\footnote{We term the distance ladder based on SNe~Ia (as opposed to the primary distance calibrator) since that is the main theme of the paper}, we require an independent calibrator distance to the host galaxies of SNe~Ia, which are typically much closer than the Hubble-flow sample ($D_L < 40$\, Mpc, i.e. $z \lesssim 0.01$, though farther out distances have been measured). This breaks the degeneracy between the peak absolute magnitude, $M$, of an SN~Ia in a given passband, (typically the $B$-band, hence, $M_B$) and $H_0$. Using Cepheid variables -- young, pulsating yellow supergiants -- to calibrate the distances to SNe~Ia host galaxies results in $H_0 = 73.04 \pm 1.04$ \kmsmpc from HST observations \citep{Riess2022}, increasing to $H_0 = 73.49 \pm 0.93$ \kmsmpc when JWST observations are included \citep{Riess2025_PerfectHost}. Both measurements are in $5$–$6\sigma$ tension with the value inferred from \emph{Planck}+$\Lambda$CDM.

Instead, the method of calibrating distances to SNe~Ia host galaxies using the tip of the red giant branch (TRGB), which traces an older stellar population in the outer regions of galaxies, finds a reduced significance of the tension.
For example, the Carnegie-Chicago Hubble Program (CCHP) finds $H_0 = 69.8  \pm 1.87$ \kmsmpc using the HST sample \citep{Freedman2019}, and $H_0 = 70.39 \pm 1.97\, {\rm km}\,{\rm s^{-1}}\,{\rm Mpc^{-1}}$ using the combined JWST+HST sample \citep{Freedman2025}. Although it has a fainter absolute magnitude, the TRGB offers several advantages over other distance indicators, such as Cepheids. These include reduced impact of in situ extinction in the gas and dust-free outer halo, well understood and calibrated corrections to the tip magnitude due to spreads in metallicity, smaller  and more controllable effects due to local crowding, and the presence of the TRGB in the outermost regions of spirals, irregular, lenticular and elliptical galaxies. 
While other probes such as strongly lensed transients, megamasers, and surface brightness fluctuations provide important $H_0$ measurements, the combined statistical and systematic uncertainties are higher than the local distance ladder.

With improvements in depth, resolution, and the longevity of HST, a sizable sample of  distances to galaxies containing SNe~Ia have been obtained using primary calibrators.  In this paper, we focus on obtaining a self-consistent estimate of $H_0$, and the uncertainty associated with it, by quantifying the systematic uncertainties in the SN~Ia analysis. 
Since the TRGB can be used for both young and old stellar populations, we use a homogeneously constructed sample of calibrator SN~Ia host galaxies with distances derived from space-based observations. 
SNe~Ia have been used extensively as distance indicators in cosmology, owing to their ``standardizable" candle nature \citep{1993ApJ...413L.105Phillips,1998A&A...331..815Tripp}. They are modeled purely empirically, and their lightcurve inference model frameworks have been significantly developed in recent decades. We aim to quantify the role of different assumptions in the SN~Ia analysis on the final $H_0$ inference. This includes different model frameworks \citep{Mandel2022, Burns2011,Kenworthy2021,Taylor2023}, different filter combinations,  galactic extinction corrections \citep{Schlafly2011,Planck2014dust}, sample selection, and peculiar velocity models \citep{Carrick2015,Mcalpine2025} among other sources of systematics. All inference tools used for analyses in this paper will be released publicly with documentation and modularity, such that improvements in any avenue \citep[new lightcurve models, more modern data, e.g.][]{2026arXiv260619429Grayling, 2025A&A...694A...1Rigault, 2025arXiv250810877A,murakami2026olduniverseyoungsne} can be added to the framework. 

In recent years, there have been several improvements in the analysis methodology of SNe~Ia. Lightcurve inference tools can broadly be categorised as continuous spectral energy distribution (SED) models, e.g. the Spectral Adaptive Lightcurve Template \citep[SALT and its updates]{Guy2007,Kenworthy2021}, BayeSN \citep{Mandel2022,Grayling2024_BayeSNHostDustRedshift,2026arXiv260619429Grayling} or discrete lightcurve models, e.g. SNooPy \citep{Burns2011}. Another distinguishing feature is that some models treat the observed color as a single value (e.g. SALT), whereas models like BayeSN and SNooPy attempt to distinguish the intrinsic color diversity from effects due to reddening by dust in the host galaxy. Moreover, compared to assumptions in recent cosmological analyses, there have been improvements made to the dust law for the Milky Way \citep{2019ApJ...886..108Fitzpatrick} and more updated maps  are now available for the line-of-sight color excess due to the dust in our galaxy. The best, current distance-ladder constraint on $H_0$ arises from a combination of $>20$ different photometric systems. They need to be cross-calibrated using stars in the fields of the SNe \citep{2022ApJ...938..111Brout,Popovic2025}. Recent updates to the calibration offsets and the filter functions for each of the photometric systems are seen to modify inference of cosmological parameters, e.g. the present day matter density, $\Omega_M$, the dark energy equation of state at  present day ($w_0$) and it's time-dependence \citep[$w_a$][]{Popovic2025, 2025arXiv251107517Popovic}. Hence, in this paper, we  include and analyse the impact of each of these developments on the final inference of $H_0$. 


\subsection{What's new in this paper}
For analysing the SN Ia distance ladder, we have a taken a few different approaches compared to previous works. They are listed here, with references to the relevant sections for further details where appropriate:
\begin{itemize}
    \item We compare the impact of different SALT SED surfaces on the inferred value of $H_0$ (Section~\ref{ssec:sys_fitmodel}). 
    \item We use an updated calibration network along with a retrained SED model from \texttt{Dovekie} to test the role of zeropoint calibration on the distance ladder. 
    \item The same SNe are fit with different filter combinations to test how $H_0$ shifts with differing wavelength region coverage (~\ref{ssec:wave_cover}).
    \item We consistently fit SED models (SALT, SNooPy, BayeSN) with alternate methodologies to the SNe in the sample to test the impact of the model framework (~\ref{ssec:sys_fitmodel}).
    \item We test the sensitivity of the cosmological inference to the maps used for Galactic extinction correction in our analysis variants (~\ref{ssec:mwdust}).
    \item We compare different peculiar-velocity computation methods, specifically adding corrections from the new analysis by the \texttt{Manticore} Project (section~\ref{ssec:pec_vel}).
    \item We develop a well-defined framework that ensures homogeneous measurement of host galaxy photometry \citep{2022JOSS....7.4508MullerBravo} and robust estimation of host properties e.g., stellar mass (section~\ref{ssec:hosts}). 
    \item  We adopt an analysis procedure that is completely blind to the inferred cosmology, and/or to the direction of shift from the variants (see Section~\ref{sec:blinding} for details).
     \item Finally, we will make the pipeline for analysis, in its entirety, available to the public after peer review. The pipeline is pythonic and runs on a laptop.
\end{itemize}
The structure of the paper is as follows. We describe our strategy to blind the analyses in Section~\ref{sec:blinding}, and our lightcurve fitting methodology in Section~\ref{sec:methodology}. In Section~\ref{sec:sample}, we describe our sample selection, and the systematics tests are detailed in Section~\ref{sec:systematics}. Results from the lightcurve fitting are described in Section~\ref{sec:lcfit_results}, and the $H_0$ inference in Section~\ref{sec:infer_h0}. We discuss our findings and present our conclusions in Sections~\ref{sec:discussion}
and \ref{sec:conclusion}. 

\section{Blinding Strategy}
\label{sec:blinding}
We performed the analysis of $H_0$ from the distance ladder, blind to both the central value and the direction of its perturbation for the alternate analysis cases. 
The lightcurve inference methodology is described below in section~\ref{sec:methodology}. For each SN~Ia, whether in the calibrator or the Hubble-flow sample, we fit each SN~Ia SED or lightcurve model with the redshift fixed to the independent estimate from the host galaxy and the galactic extinction set from the Milky Way dust map. The only parameters that are looked into are the reduced $\chi^2$, $\chi^2_\nu$, and the associated uncertainty, $\sqrt{2/\nu}$ for fit quality. We decide the lightcurve parameter and sample selection criteria (Section~\ref{sec:sample}) before looking at any of the individual SN lightcurve parameters. 
For each variant and subsample, the lightcurve fit parameter values are only unblinded once the final calibrator and Hubble-flow sample, along with the analysis variants, is frozen. While we inspect the lightcurves of the SNe visually after the fit, the final sample is only constructed from the selection described in section~\ref{sec:sample}. At this stage, no cosmology is computed.

Once the lightcurve parameters have been evaluated, we test our pipeline for $H_0$ inference with the different analysis variants stated in this work. Details of the $H_0$ inference are described in section~\ref{sec:infer_h0}. We do not inspect the value of $H_0$ or the direction of the shift due to any of the variants before unblinding. The final set of variants is frozen before unblinding. The true value was blinded in two stages. First, before the analysis variants were frozen, we only tested the pipeline with simulated distances - i.e. with an $M_B$ input by band. Secondly, once the variants were frozen, testing the pipeline was done with  distances that had an offset applied and known by one member of the team who did not  participate in the SN analysis (I-S. Jang). This offset was only removed during an unblinding telecon. Prior to the telecon, all plots, tables and numbers for the shifts in $H_0$ were mentioned as absolute values in the text. The central value of $H_0$ was always written as ``NN" in the pre-unblinding editing - as it was not known by any member of the team.   
We emphasize that in the companion study (see Section 4 of \companioncite{Jang2026}), the TRGB measurement (i.e., the tip not the distance) was also conducted blinding with offsets applied to the CMD and it was only unblinded after all the analysis was completely . 
Only the SN~Ia nuisance parameters, e.g. the width-luminosity, color-luminosity relation coefficients, host properties step and the intrinsic scatter were unblinded during the testing phase. This was used to compare to literature values and see if there were significant variations. 
\subsection{Post unblinding analysis}
No analysis output was changed after unblinding. Only sensitivity checks with the direction of the shift were conducted after unblinding - and not before. These are summarized in sections~\ref{sec:infer_h0},~\ref{ssec:sample_select_discuss} and~\ref{sec:filter}. The central value, statistical and systematic error has not been changed. 

\begin{figure*}
\includegraphics[width=.9\textwidth]{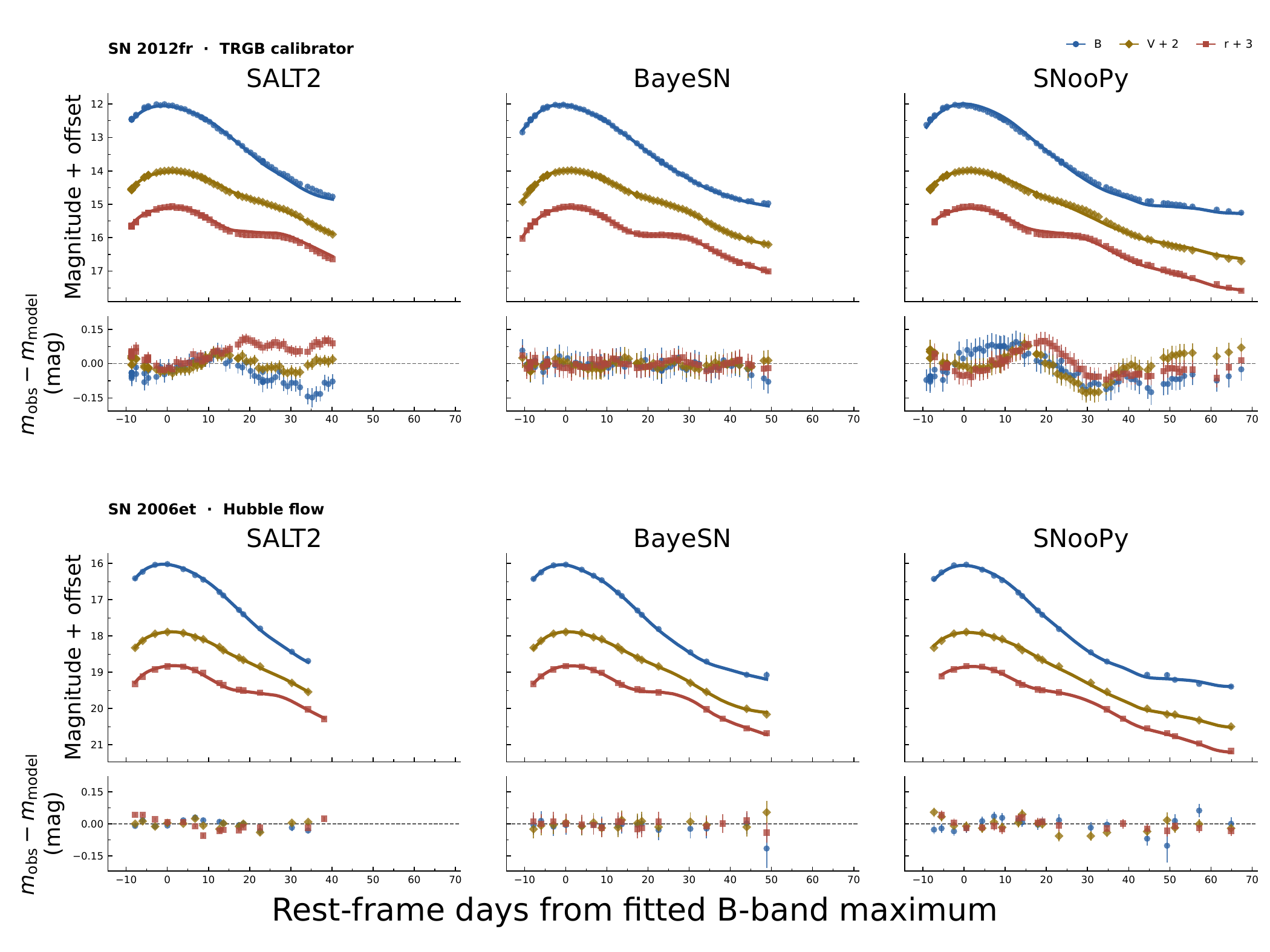}
\caption{Example lightcurve fits with the SALT (left), BayeSN (middle) and SNooPy )(right) models to the data in our sample. We show an example SN from the calibrator set (SN2012fr) and one from the Hubble flow (SN2006et).  From a visual inspection, Residuals are plotted in the bottom panel. We can see visually that there is less structure in the residuals for BayeSN compared to SNooPy or SALT2.}
\label{fig:lcfit}
\end{figure*}


\section{Methodology}
\label{sec:methodology}

This section describes the methodology for our analysis. SNe~Ia form the second and third rung of the distance ladder to measure $H_0$. They are used to infer $H_0$ as
\begin{equation}
\mathrm{log}\, H_0 = \frac{M_B + 5a_B + 25}{5},
\label{eq:h0_intro}
\end{equation}
where $M_B$ is the absolute magnitude of SNe~Ia and $a_B$ is the intercept of the Hubble diagram. The absolute magnitude is inferred from an apparent magnitude of the SN~Ia and an independent distance to the host galaxy. This sample of SNe~Ia that predominantly contributes to the inference of $M_B$ is hereafter referred to as the calibrator sample.  The intercept of the Hubble diagram is inferred using the apparent magnitude-redshift relation of SNe~Ia. The sample of SNe~Ia that predominantly contributes to the inference of $a_B$ is known as the Hubble-flow sample. The Hubble-flow sample contains SNe~Ia that are more distant than the calibrator sample. The apparent magnitude of an SN~Ia is, therefore, crucial for both quantities in the $H_0$ inference (details of the inference methodology are in Section~\ref{sec:infer_h0}). In this section, we focus on the method to compute the apparent magnitude, or equivalent quantity from the SN~Ia and also summarize the source of the independent distance.  SNe~Ia are ``standardizable" candles, i.e., their observed peak magnitude needs to be corrected for relations with both SN~Ia and host galaxy properties.  

Section~\ref{ssec:preselect} describes the source of the SN~Ia data and the parent samples from which both the calibrator and Hubble-flow samples are constructed. We then describe the lightcurve fitting methodology for each of the three families of model frameworks tested in this work, i.e. SALT, BayeSN, SNooPy. Section~\ref{ssec:hosts} describes the process to obtain host galaxy masses and Section~\ref{ssec:abs_cal} summarizes the method to use the TRGB as the primary distance indicator. We discuss the final sample selection in Section~\ref{sec:sample}, since the sample construction depends on the lightcurve fit results, e.g. parameter inference, goodness of fit. 

\subsection{Sample Pre-Selection}
\label{ssec:preselect}
For our pre-selection of the SN sample, we begin with all SN~Ia in the calibrator sample which have distances in \companioncite{Jang2026}. This includes SN~Ia observed with several different instruments, telescopes and photometric systems. We summarize the data sources in Table~\ref{tab:lightcurve_filters}. 

Our Hubble-flow sample is comprised of (a) the Carnegie Supernova Project, third data release \citep{Krisciunas2017}, (b)  the CfA Supernova Program 3 and 4 \citep{Hicken2009,Hicken2012} and (c) the Foundation Supernova Survey \citep{Foley2018}. There are other low-$z$ samples, e.g. from the LOSS survey \citep{Ganeshalingam2010} or SOUSA \citep{2014Ap&SS.354...89Brown}, that we do not use, to avoid systematic uncertainties arising from using multiple different surveys from different telescopes, instruments and filter systems.  


 \input{tables/pec_sne_hf}

\subsection{Lightcurve Fit Models}
\label{ssec:lightcurve_models}
To infer lightcurve parameters, and therefore, distances to SNe~Ia, there are several different approaches in the literature. We summarize the ones used in this work below, broadly as \texttt{SALT}, \texttt{BayeSN} and \texttt{SNooPy}. An example of a fit of all three models to a calibrator and Hubble-flow SN~Ia is shown in Figure~\ref{fig:lcfit}.
\subsubsection{SALT}
Currently, the most widely used lightcurve fitting algorithm is the Spectral Adaptive Lightcurve Template - 2 \citep[SALT2;][]{2007A&A...466...11Guy}, based on the SALT method \citep{2005A&A...443..781Guy} and we use this in our analysis. The SALT2 model treats the color entirely empirically and is used to find a global color-luminosity relation. We use the most updated, published version of SALT2 \citep[SALT2.4, see][]{2010A&A...523A...7Guy} as implemented in \texttt{sncosmo} v2.1.0 \footnote{\url{https://sncosmo.readthedocs.io/en/v2.1.x/}} \citep{2025zndo..15019859B}. In the fitting procedure, we correct the SN fluxes for extinction due to dust in the Milky Way (MW). We use extinction values for the SNe from the dust map in \citet{Schlafly2011}. These are updated galactic extinction maps that find that the extinction values from \citet{1998ApJ...500..525Schlegel} were overestimated. We use the widely applied galactic reddening law, proposed in \citet{2019ApJ...886..108Fitzpatrick} for MW extinction, hereafter known as the F19 law. For the extinction corrections, we use the canonical value for the total-to-selective absorption, $R_V = 3.1$.

The SALT2 model assumes a parametrization from \citet{1998A&A...331..815Tripp} 

\begin{equation}
    \mu_{\rm B} = m_{\rm B} + \alpha x_1 - \beta c - M_{\rm B}.
    \label{eq:tripp}
\end{equation}
For our analysis, we only fit the lightcurves in the phase range between -10 and +40\,d, as recommended in \citet{2025A&A...694A...2R}. The fitted parameters for the SNe~Ia in our sample are presented in Table~\ref{tab:salt_sample_fits}.

\subsubsection{SNooPy}
\label{ssec:snoopy}
SNooPy is a lightcurve inference tool that is based on templates which are generated in broad filter passbands in which the SNe~Ia that are used for the template are observed. Unlike the aforementioned models, which work on the SED level, SNooPy works on the lightcurve level, hence, the data for the SNe need to be $K$-corrected to the rest-frame of the SN and $S$-corrected to the filter system of the template. In our analysis, we use \texttt{SNooPy}'s internal framework to simultaneously $K$-correct the photometry using \citet{Hsiao2007} while fitting for the lightcurve parameters. 
SNooPy provides the peak magnitude in each of the fitted filters, a lightcurve color-stretch parameter $s_{\rm BV}$, and the color excess of the host galaxy, $E(B-V)_{\rm host}$ -- the latter parameter is only computed in specific models detailed below. The $s_{\rm BV}$ parameter is defined as the phase at which the $B-V$ color curve is at its maximum value, also referred to in the literature as the time of onset of the Lira Law ($t_L$) \citep{Lira1996,2015MNRAS.448.1345D}, normalized to 30d. The advantage of $s_{\rm BV}$ as a decline rate parameter, compared e.g., to $\Delta m_{\rm 15}$(B), is that it orders the fast-decliners by luminosity more robustly \citep{2014ApJ...789...32B}. SNooPy has been used with both Cepheid and TRGB calibrators for inferring $H_0$ \citep{Burns2018,Freedman2019,2024ApJ...970...72U,2025ApJ...985..203F}.

SNooPy has two approaches to infer the color of the SN. It can either be inferred as the observed $(B-V)$ color (or any other filter combination, hereafter referred to as $(X-Y)$) at a specified epoch, typically taken to be the time of $B$-band maximum. The other possibility is to simultaneously fit multiple filters for $R_V$ and $E(B-V)$, which is then used to correct the inferred peak magnitude. In the latter method, known in the literature as the ``extinction method" there will be a ``blue-edge" to the observed distribution of colors, as extinction can only make the colors redder. As the intrinsic color can dependend on the lightcurve ordering parameter \citep[e.g.][]{Phillips1999,2014ApJ...789...32Burns}, the blue-edge has to be inferred from the color-$s_{\rm BV}$ plane. As this is sensitive to the sample used for inferring the color-$s_{\rm BV}$ plane, and the sample may not be representative of our analysis sample, we do not proceed with this method. 

For our analysis we use the \texttt{max\_model} in SNooPy v2.7.3 with the $s_{\rm BV}$ ordering parameter to fit both the calibrator and Hubble-flow SNe. We choose this model such that we can constrain the population level parameters independently for our sample. The standardized peak magnitude in a reference filter, $X$, is given as 

\begin{equation}
    m_{\rm X, SNPy} = m_X - P^N (s_{\rm BV}- 1) - R (X-Y)
    \label{eq:mb_snpy}
\end{equation}
and the covariance associated with the parameters. Here $m_X$ is the observed peak in the $X$-band, $P_N$ is the nth order polynomial coefficient and $(X-Y)$ is the observed pseudo-color at peak. $P^N$ are the polynomial coefficients for correcting $m_X$ with $s_{\rm BV}$, we assume $N=2$ \citep[see also][]{Burns2018}, i.e. we fit the standardization relation to quadratic order in $s_{\rm BV}$. $R$ is a generic color-luminosity relation coefficient, as it does not distinguish between the intrinsic and dust components. Since the aim is to compare the \texttt{SNooPy} results with the fiducial case, which uses the SALT2 SED, we use the reference filter as the $B$-band, i.e. $X=B$-band. Similarly for the color, we regress against the $B_{\rm max} - V_{\rm max}$ pseudo-color, i.e. $Y=V$-band. An important benefit of the \texttt{max\_model} relative to the \texttt{EBV\_model} is that the population level parameters, i.e. $P^N$ and $R$, can be inferred from the data. 

In Equation~\ref{eq:mb_snpy}, $X = B$ and $Y = V$ if the SN is observed with the $B$ and $V$ filters, e.g., for the CSP and CfA compilations. However, a substantial number of low-$z$ SNe are now being observed in the $gri$ filters, specifically in our sample, such as the Foundation compilation. For the Foundation sample, all SNe with $z < 0.0433$ have the observer-frame $g$-band mapped to the rest-frame $g$ band as well, therefore, we cannot combine it with inference in the rest-frame $B$ band. To combine the different filter systems of $BVr$ and $gr$ filter sets, we fit SNooPy forcing the Foundation filters $g$ and $r$ to be mapped to $B$ and $V$ in the rest-frame, which we term as ``SNooPy-BVRest". Parameter fits are reported in Table~\ref{tab:snoopy_sample_fits}.
Alternate restband mappings are explored in section~\ref{sec:discussion}. 
\subsubsection{BayeSN}
\label{ssec:bayesn}
BayeSN is a hierarchical Bayesian model of continuous time-dependent SN~Ia SEDs, and generalises the previous optical-NIR light curve models of \citet{2009ApJ...704..629Mandel,2011ApJ...731..120Mandel}. It models two populations contributing to the observed color; an intrinsic component and a component for extinction from host galaxy dust. As the SALT model uses a single color term for intrinsic and dust effects, BayeSN presents a different approach to SN~Ia distance inference.
For details of the BayeSN model, we refer the reader to \citet{Mandel2022}. We present a concise summary of the model here. The complete wavelength- and time-dependent rest-frame SED is given by
\begin{multline}
    -2.5 {\rm log}_{10} \left(\frac{S_s(t,\lambda_r)}{S_0(t, \lambda_r)}\right) = M_0 + W_0(t,\lambda_r) + \delta M_s 
    \\ + \theta W_1(t,\lambda_r) + \epsilon_s(t, \lambda_r) + A_{\rm V,s}\xi(\lambda_r, R_{V,s}).
\label{eq:bayesn_sed}
\end{multline}
In this equation, $S_0$ is the baseline spectral template from \citet{Hsiao2007}, spanning from optical to NIR wavelengths, however, in this work we focus on the optical part of the SED. $M_0$ is an arbitrary normalization constant and $W_0$ is a warping term that matches the Hsiao template \citep{Hsiao2007} to the average intrinsic SED of an SN~Ia. $W_1$ is a functional principal component (FPC) that describes the first mode of the intrinsic SED variation across the population. Along with the SN level parameters $\theta$, this captures the ``broader-brighter" width-luminosity relation \citep{1993ApJ...413L.105Phillips,Phillips1999}. The per-SN gray offset, $\delta M_s$ is drawn from a normal distribution $\mathcal{N}(0, \sigma_0^2)$, where $\sigma_0$ acts an intrinsic scatter parameter and is fitted in model training. The parameter $\epsilon_s$ describes the residual intrinsic color variations in the SED. The final term in the model describes the dust extinction in the SN~Ia host galaxy with the per-SN term of $A_V$, i.e. the extinction in $V$-band and a dust law modeled by the \citet{1999PASP..111...63Fitzpatrick}. 
 
The fits are all performed in the Stan probabilistic programming language \citep{Carpenter2017,Stan2020}. The joint posterior over all individual and global parameters is sampled using a Hamiltonian Monte Carlo algorithm \citep{Hoffman14,Betancourt16}. 
As calibrator and Hubble-flow objects are observed in a wide range of filters, we require a model that is trained across the  $BgVri$ wavebands. The model was trained in \citet{2023ApJ...956..111W}, which details the  robustness tests. The model has been applied previously for distance computation in \citet{2024MNRAS.531..953Grayling,2023MNRAS.524..235Dhawan} as well as for lensed supernovae, e.g. in \citet{Pierel2024, 2026arXiv260619429Grayling}. Our lightcurve fits return  estimates of the photometric distance $\mu_{\text{SN}}$, extinction $A_V$, and lightcurve shape $\theta$ parameters -- which are the summary statistics we use for cosmological inference. For the final inference of $H_0$, $\mu_{\text{SN}}$ acts as a ``standardized" magnitude since it includes the components described in Equation~\ref{eq:bayesn_sed}. Parameters $\theta$ and $A_V$ inform the sample selection. We run the sampler with 250 warmup and 250 sampling steps and ensure that $\hat{R} < 1.1$, i.e. the chains have converged.  Resulting parameters are reported in Table~\ref{tab:bayesn_sample_fits}. 
\input{tables/salt_params_calib_hubflow}.

\begin{figure}
    \centering
    \includegraphics[width=0.5\textwidth]{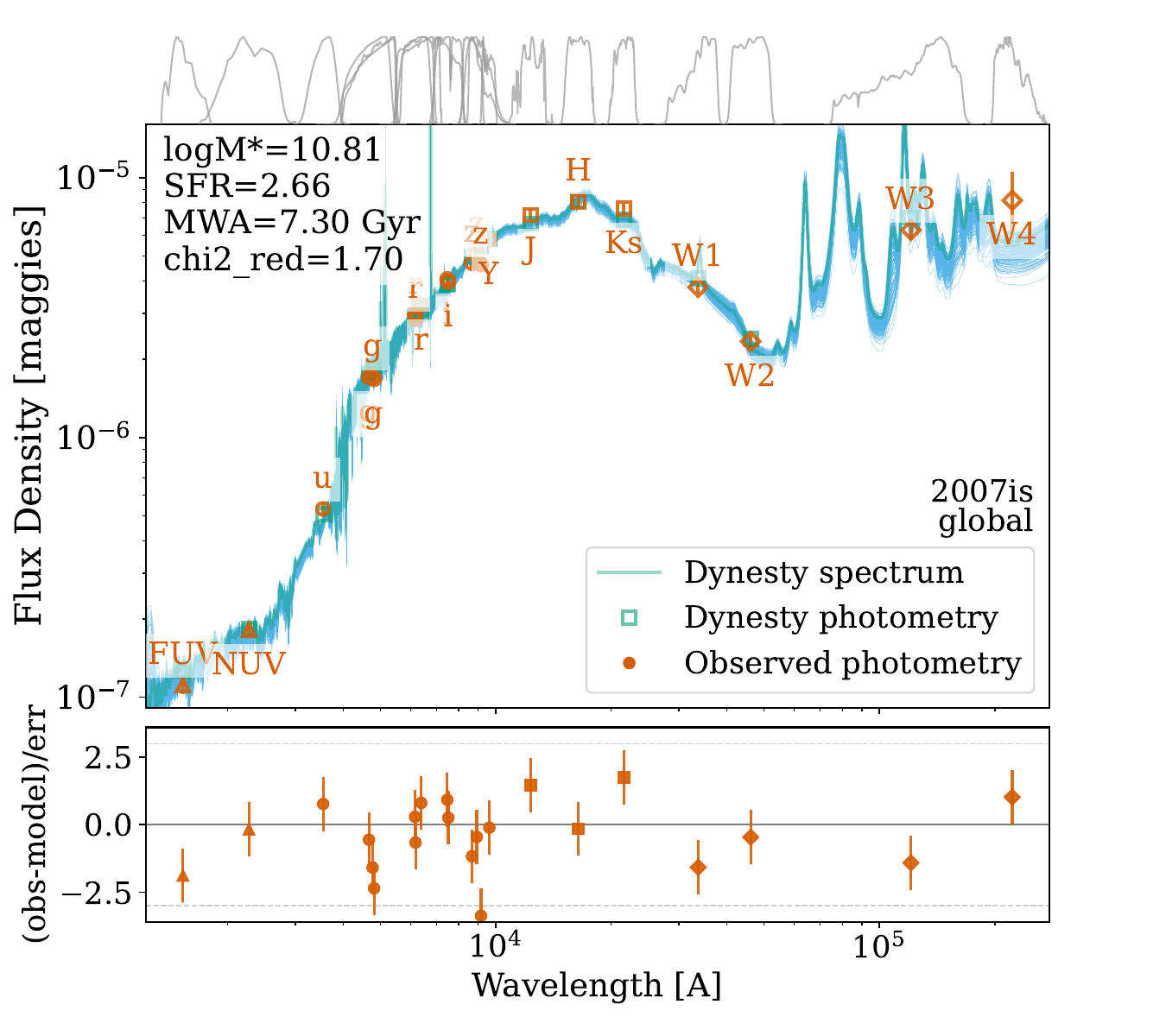}
    \caption{\texttt{prospector} SED fit of the host galaxy global photometry using \texttt{HostPhot} for an example galaxy (SN~2007is). Based on the inferred stellar mass, this galaxy would be in the high mass bin. See section~\ref{ssec:hosts} for details.}
    \label{fig:host_mass}
\end{figure}
\subsection{Host Galaxy Masses}
\label{ssec:hosts}
The properties of the host galaxy have been known to be correlated with the SNe Ia Hubble residuals \citep{Sullivan2010_HostDependence,Kelly2010_HostMassHubbleResiduals,Lampeitl2010_SDSSHostGalaxies}. While correlations have been observed with metallicity, age, and star formation rate \citep[e.g.][]{Childress2013_SNfactoryHostProperties,Rigault2015_StarFormationBias}, the most common property to regress the Hubble residuals against is the stellar mass, as it is the property best constrained by broad-band photometry of the host. 

We obtain ultraviolet to mid-infrared photometry using \texttt{HostPhot} v3.2.3 \citep{2022JOSS....7.4508MullerBravo}, following the procedure developed for the SAINTS host-galaxy analysis (Galbany et al., in prep.).  \texttt{HostPhot} downloads public image cutouts centered on each host from \textit{GALEX} \citep{2005ApJ...619L...1M} in the ultraviolet, the Panoramic Survey Telescope and Rapid Response System Data Release~1 (Pan-STARRS\,1; \citealt{2016arXiv161205560C}), the Dark Energy Survey (DES; \citealt{2021ApJS..255...20A}), the DESI Legacy Imaging Surveys \citep{2019AJ....157..168D}, the Sloan Digital Sky Survey (SDSS; \citealt{2000AJ....120.1579Y}) and SkyMapper \citep{2019PASA...36...33O} in the optical, 2MASS \citep{2006AJ....131.1163S}, VISTA \citep{2013Msngr.154...35M,2013Msngr.154...32E} and UKIDSS \citep{2007MNRAS.379.1599L} in the near-infrared, and the unWISE coadds \citep{2014AJ....147..108L} of \textit{WISE} \citep{2010AJ....140.1868W} in the mid-infrared. For each host we build an optical $riz$ coadd of the reference survey (Pan-STARRS\,1, DES or SkyMapper, or a $grz$ coadd for the Legacy Surveys) and detect sources on it with \texttt{SEP} \citep{2018ascl.soft11004B}, cross-matching them with \textit{Gaia} to identify foreground stars. Every source other than the host is masked with an elliptical aperture scaled from its Kron radius, and the same mask is applied to the images of all surveys. Where the automatic masking failed, the detection and masking parameters were adjusted by hand after visual inspection. The global photometry is measured in a single elliptical aperture defined on the masked coadd, with its shape set by the second-order moments of the host light. Starting from the Kron radius, the aperture is grown until the enclosed flux changes by less than $\sim$0.1\%, and it is then applied unchanged to every band. All fluxes are corrected for Milky Way extinction with the \citet{1998ApJ...500..525S} dust maps, rescaled following \citet{2011ApJ...737..103S}, and the \citet{1999PASP..111...63F} law with $R_V=3.1$, integrated through the transmission curve of each filter.

The SED is fit with stellar population synthesis (SPS) models via the software \texttt{prospector} \citep{2017ApJ...837..170L, 2021ApJS..254...22J}, which is built on FSPS \citep{2009ApJ...699..486C,2010ApJ...712..833C}, with the MIST isochrones and the MILES stellar library. We adopt the fiducial model of Galbany et al. (in prep.), whose choice and systematic uncertainties are discussed there. The initial mass function is that of \citet{2003PASP..115..763C}, and the star formation history is non-parametric, binned in seven age bins and parameterised by the logarithmic ratios of the star-formation rate between adjacent bins, with the continuity prior of \citet{2019ApJ...876....3L}. The two most recent bins span 0--30 and 30--100~Myr, and the remaining edges are logarithmically spaced up to the age of the Universe at the host redshift \citep{2024ApJS..270...12W}. Nebular emission is included, dust attenuation follows \citet{2013ApJ...775L..16K}, and the absorbed starlight is re-emitted in the infrared with the \citet{2007ApJ...657..810D} templates under energy balance. The redshift is fixed to the host value, and the nine free parameters are the total stellar mass formed, the stellar metallicity, the diffuse dust optical depth and the six SFR ratios. A 5\% uncertainty floor is added in quadrature to all fluxes, and the posterior is sampled with \texttt{dynesty} \citep{Speagle2020}. Hosts with fewer usable bands than free parameters are not fit. We adopt the surviving stellar mass, i.e.\ the mass formed multiplied by the fraction still in stars, and quote the median and 16th--84th percentiles of its posterior. The fit to the host of SN\,2007is is shown as an example in Figure~\ref{fig:host_mass}.
In this study, we focus on the global stellar mass which is the most commonly used parameter to regress against the Hubble residuals. As an alternate case, we also use a local host property, the local restframe $(g-z)$ color \citep[similar to][]{2025A&A...695A.140Ginolin}. This is because local properties are more likely to directly impact the SN~Ia properties. 
We defer more detailed exploration of the impact of other host galaxy properties to a future study. The two parameters from the host analysis are therefore the global stellar mass and local $(g-z)$ color. We split the stellar mass at $M = 10^{10} {\rm M_\odot}$ and local color at $(g-z) = 1.126 mag$, the median of the sample.
\input{tables/snoopy_params_tabs}

\subsection{Absolute Calibration of the Distance Scale}
\label{ssec:abs_cal}

We have described the methodology above for inferring the SN~Ia lightcurve parameters. In Equation~\ref{eq:h0_intro}, $M_B$ is inferred from the difference between the corrected peak magnitude (or SN distance) and an independent distance measurement to the host galaxy, hereafter referred to asq the calibrator distance. 

In this study, we aim to calibrate the peak luminosity of SNe~Ia across all host galaxy types, i.e. both old and young stellar populations. We therefore require a calibrator that can be found in SN host galaxies of all types. We use the TRGB to infer the distances to these host galaxies. The TRGB is an excellent distance indicator as it signposts the helium flash for low mass stars at the end of their red giant branch (RGB) phase \citep{Lee1993,Salaris2002} and appears as a discontinuity in the luminosity function. It has well-understood physics of thermonuclear runaway \citep{1997MNRAS.289..406Salaris,2017A&A...606A..33Serenelli}. As the RGB stars are found in the outer halo, they are less sensitive to the confounding effects of dust extinction, metallicity and stellar crowding \citep[e.g.][]{Freedman2019}. 

We measure $M_B$ from a sample of SNe~Ia for which the host galaxies have deep, high-resolution imaging from the 
\emph{Hubble Space Telescope (HST)}. The data were taken as part of multiple observing programs to obtain TRGB distances to nearby galaxies - most only hosting on SN but some have more than one, including cases when an SN exploded after data for the host was already taken.  The sample is homogeneously analysed and the details of the analysis are in a companion paper \companioncite{Jang2026}. There are a total of 26 host galaxies for which the HST is sufficiently deep for an accurate and precise TRGB estimate. All the TRGB measurements are made in the F814W filters (closest to the ground-based $I$-band) to minimize any cross-calibration uncertainty. The $I$-band is also known to be the wavelength regime in which the TRGB has the shallowest slope, ideal for using it as a standard candle \citep[e.g., see][]{Lee1993,2019ApJ...880...63M}. 
The TRGB measurements of the host galaxies are converted to distances using an inferred absolute magnitude of the tip using primary anchors. These anchors include the maser galaxy NGC4258, detached eclipsing binaries in the large magellanic cloud, and parallaxes in the Milky Way. Details on the computation of the absolute magnitude are presented in \cite{Jang2026} and \citet{Freedman2021}. Any changes to the absolute calibration of the TRGB will impact the distance scale and hence, $H_0$, systematically.
Based upon the analysis in \companioncite{Jang2026} the TRGB systematic error bar is 0.038 mag, i.e., 1.20 ${\rm km\,s^{-1}\,Mpc^{-1}}$. 

\section{Sample Selection}
\label{sec:sample}
In this section, we define the criteria for SNe~Ia from the starting sample to make it to the final sample for cosmological analyses. As in previous studies, the selection is made both on photometric and spectroscopic properties. 

We remove all objects that are spectroscopically similar to SN~1991bg, Type Iax SNe, Type Ia-CSM as classified in the original sample papers \citep{Hicken2009,Hicken2012,Foley2018,Krisciunas2017}. The SNe~Ia removed as outliers are summarized in Table~\ref{tab:sn_exclusion_classes}. As there is debate about whether SN1991T-likes are a separate subclass or an extension of normal SNe~Ia \citep{2022ApJ...938...47Phillips, 2024ApJS..273...16Phillips}, we include them in the fiducial analysis and treat removing SN~1991T-likes as a variant.
Furthermore, as we are conducting an analysis with different lightcurve inference tools, for each lightcurve model case we also select based on the goodness of fit. We define two criteria for determining a good fit. The first is that the reduced $\chi^2$, i.e. $\chi^2_\nu=\chi^2 / \nu$, where $\nu$ is the number of degrees of freedom, is within 3$\sigma$ of unity, where $\sigma = \sqrt{2 / \nu}$. 


In addition to the above selection of spectroscopic subtyping as not peculiar and the goodness of fit selection, we also apply lightcurve model specific selection criteria. We summarize these criteria and the number of SNe that pass each cut in Table~\ref{tab:sample_selection_filters}. 
\input{tables/bayesn_params_tab}
\subsection{Photometric Error Floors}
 We note that the errors for the photometry could be under estimated. This could be for any of several reasons pertaining to the instrument / filter calibration or imperfections in the model. This is particularly true since the calibrator sample is assembled over the course of several decades - with systems that were not designed for precision cosmology. 
We encapsulate this by adding an error floor to the photometry of both the calibrator and Hubble-flow sample. We add the error in quadrature to the reported flux errors as a percentage of the observed flux. We test this in bins of 1$\%$ from 0 to 5$\%$. We keep the SN in the sample with the cases of N$\%$ error floor if the SN passes the goodness of fit criterion and the lightcurve model parameter criteria for that error floor. If for an SN, more than one error floor value gives a good fit and lightcurve parameters within range, we select the case for which the best fit $\chi^2_\nu$ is closest to 1. Previously, studies have used the FITPROB criterion \citep{Scolnic2018_Pantheon,Brout2022_PantheonPlus,2024ApJ...975...86Vincenzi, 2025A&A...694A...1Rigault} for selecting the good fits that pass in the sample. For our sample a FITPROB of 0.0013 is the threshold and only 14 out of the 30 calibrators would pass, which would shrink the sample size too aggressively. Hence, we implement the $\chi^2_\nu$ cut with an incremental error floor. This error floor is applied at an SN-level since we are dealing with several different photometric  systems, filters, surveys. However, we also test the impact of applying this cut without the zero floor and with a fixed error floor across the sample. 

In this analysis, we aim to apply selection cuts as uniformly as possible. However, the three families of models fitted to the SN lightcurves differ in their prescriptions and philosophies. Notably, BayeSN is a hierarchical bayesian framework which outputs samples for the inferred SN parameters. In this case, a $\chi^2$ is not strictly the best determinant of the goodness-of-fit. We use a posterior predictive criterion to determine whether an SN passes the quality. For each posterior draw $\phi$, we calculate 
\begin{equation}
    T_{\rm obs} (\phi) = \sum_{i=1}^{N_{\rm obs}} \frac{|F_i - F_{\rm model,i}(\phi)|^2}{\sigma_i^2}
\end{equation}
We then generate a lightcurve from that same draw and uncertainties and compute $T_{\rm rep}$ for 250 draws. 
\begin{equation}
    F_i^{\mathrm{rep}}
    \sim
    \mathcal{N}\left(
        F_{\mathrm{model},i}(\phi),
        \sigma_{\mathrm{eff},i}^{2}
    \right).
\end{equation}
Their discrepancy is
\begin{equation}
    T_{\mathrm{rep}}(\phi)
    =
    \sum_{i=1}^{N_{\mathrm{obs}}}
    \frac{
        [F_i^{\mathrm{rep}}-F_{\mathrm{model},i}(\phi)]^2
    }{
        \sigma_{\mathrm{eff},i}^{2}
    }.
\end{equation}
The posterior predictive probability is
\begin{equation}
    p_{\mathrm{PPC}}
    =
    P\left(
        T_{\mathrm{rep}}(\phi)
        \geq T_{\mathrm{obs}}(\phi)
        \mid \boldsymbol{F}
    \right).
\end{equation}
We select objects with $p_{\rm PPC} \geq 0.01$
\subsection{Lightcurve quality cuts}

After the goodness of fit tests above, we select the final sample based on the lightcurve parameters and their respective uncertainties. A summary of the cuts and the sample removed at each stage is presented in Table~\ref{tab:sample_selection_filters}. Along with the goodness of fit cut, we also remove SALT fits with $\sigma(t_0) \geq 2$\,d and  $\sigma(x_1) \geq 2$. We make two main kinds of selections, on the validity of the lightcurve model and the quality of the lightcurve fit. For the SALT2 model, we select SNe~Ia with $-3 < x_1 < 3$ and $-0.3 < c < 0.3$, as the template is not well-defined outside these limits and SNe~Ia outside this range might belong to a peculiar sub-population. For a like-for-like comparison, we apply this selection cut to all the SALT models considered in this work.
For BayeSN, we use $-3 < \theta < 3$ and $ A_V < 0.9$ and for SNooPY we select the objects with $0.5 < s_{BV} < 1.2$ and $(B_{\rm max} - V_{\rm max})  < 0.3$ (to be similar to SALT2 $c < 0.3$)  for the same reason, i.e., the template is not well defined outside of these parameter ranges \citep[see also][]{2024ApJ...970...72Uddin}. 

\subsection{Chauvenet Criterion}
We apply a Chauvenet criterion, to the pulls of the SNe after fitting for the nuisance parameters. The pulls are preferred over the residuals to not bias against the low-$z$ SNe~Ia which would have a high scatter due to a larger impact of peculiar velocity uncertainties. 
\input{tables/table5_selection}

\section{Systematics Categories}
\label{sec:systematics}
This section describes how each category of systematic error is tested and the different options for each grouping. We have four approximately separable groups of systematic uncertainties. The first is the difference in the underlying lightcurve fitting model, the second is lightcurve analysis variants, the third is the sample selection difference which we describe together with the $H_0$ inference in Section~\ref{sec:infer_h0} and, finally, the peculiar velocity correction. 

We test the role of SN~Ia systematics in the distance ladder by performing the analysis with different sets of assumptions and inputs and testing the impact on the final parameter estimate. We have detailed the tested for each group of systematics. 

\subsection{Model Framework}
\label{ssec:sys_fitmodel}
SN~Ia lightcurve fitting and distance inference can be divided into two categories based on how the SN color is treated, as mentioned above in section~\ref{ssec:lightcurve_models}. Models like SALT and subsequent advancements treat color as a single quantity, which does not differentiate between intrinsic and extrinsic effects, which is also true of SNooPy when using the max\_model. Along with the BayeSN and SNooPy here, we use three variants of the SALT model, namely, SALT2, SALT3 and Dovekie. 
\citet{Popovic2025} reweighted and in some cases shifted the filter functions for some of the low-$z$ sample in the process of retraining the SED model. For the Dovekie fits in this work, we have adopted the new filters. This specifically impacts the CSP B and V filters as well as the CfA3 Keplercam and 4Shooter B-band filters, and the CfA4 Keplercam filters (BVri). In appendix~\ref{sec:filter}, we list the filters for each SN, showing which SNe are impacted by this update. For our systematics assessment, we include the above SALT models along with the \texttt{BayeSN} and \texttt{SNooPy} inference as described in sections~\ref{ssec:bayesn} and ~\ref{ssec:snoopy} respectively. 

\subsection{Lightcurve Analysis Variants}
Along with the fitting method itself, there are analysis choices that one adopts when inferring the lightcurve parameters. We test different variants including zeropoint correction, wavelength coverage selection and Milky Way extinction. 
\subsubsection{Filter Functions and Calibration Zeropoint}
\label{ssec:calibration}
Accurate calibrating the filter functions for the instruments on which the SNe are observed is crucial. Studies have shown that this can significantly impact cosmological inference, e.g. dark energy equation of state parameters $w_0$, $w_a$ \citep{2022ApJ...938..111Brout,2025arXiv251107517Popovic}. As SNe~Ia in both the calibrator and Hubble-flow samples are observed by several different telescopes and instruments, they need to be cross-calibrated. These are not independent of the model framework, in that specific calibration network are designed with an underlying SED model, we therefore, varying them together with the SED model most appropriate for that network. 
We test how the different calibration networks impact the final inference of $H_0$.
For the SALT2 and SALT3 lightcurve models, we apply zeropoint corrections and use filter functions from the {\it Fragilistic} calibration \citep{2022ApJ...938..111Brout}. For the Dovekie model, we use the calibration and filter functions supplied in \citet{Popovic2025}. 
We clarify that since the SNe~Ia observed with the Bessell-BVRI filters are not cross-calibrated in either the {\it Fragilistic} or {\it Dovekie} calibration networks, we do not correct the photometry for those SNe. 
We also infer cosmology with no zeropoint correction applied to any of the SNe in either the calibrator or Hubble-flow rungs of the distance ladder, which is an extreme case assumption. This allows us to test how much the zeropoint correction impacts the final number. 

\subsubsection{Wavelength Coverage}
\label{ssec:wave_cover}
In this work, we also test whether the distances derived from different filter combinations are consistent and how that impacts cosmology. 
Previously, analyses with SALT2 \citep[e.g.,][]{Foley2018,Jones2019,2022MNRAS.510.2228Dhawan} only analysed SNe~Ia data in the wavelength region $\sim 3000 < \lambda < 7000$ \AA\, since the model was not performing well in redder regions. 
However, with improvements to the SALT model, as well as models which are optimized to redder filters, e.g. BayeSN, SNooPy, we test how the wavelength coverage impacts the inference of $H_0$. 

For empirical models well defined at $\lambda > 7000 $ \AA\, we assume two cases of wavelength coverage. For the first case, we only use the SN lightcurves in the wavebands with $\lambda \leq 7000$ \AA\, to allow for a homogeneous comparison with SALT2. Secondly, we also include the observations in the $i$-band where other lightcurve models are defined. We refer to the former case as ''no-$i$" and the latter as ``with-$i$", e.g. for the CSP Hubble-flow the ``no-$i$" refers to $BVR$ and for the Foundation sample this refers to $gr$ filter combinations. Similarly, the with-$i$ case includes the $i$ band in both samples. For our fiducial case we use no-$i$. 

\begin{figure*}
    \centering 
    \includegraphics[width=\textwidth]{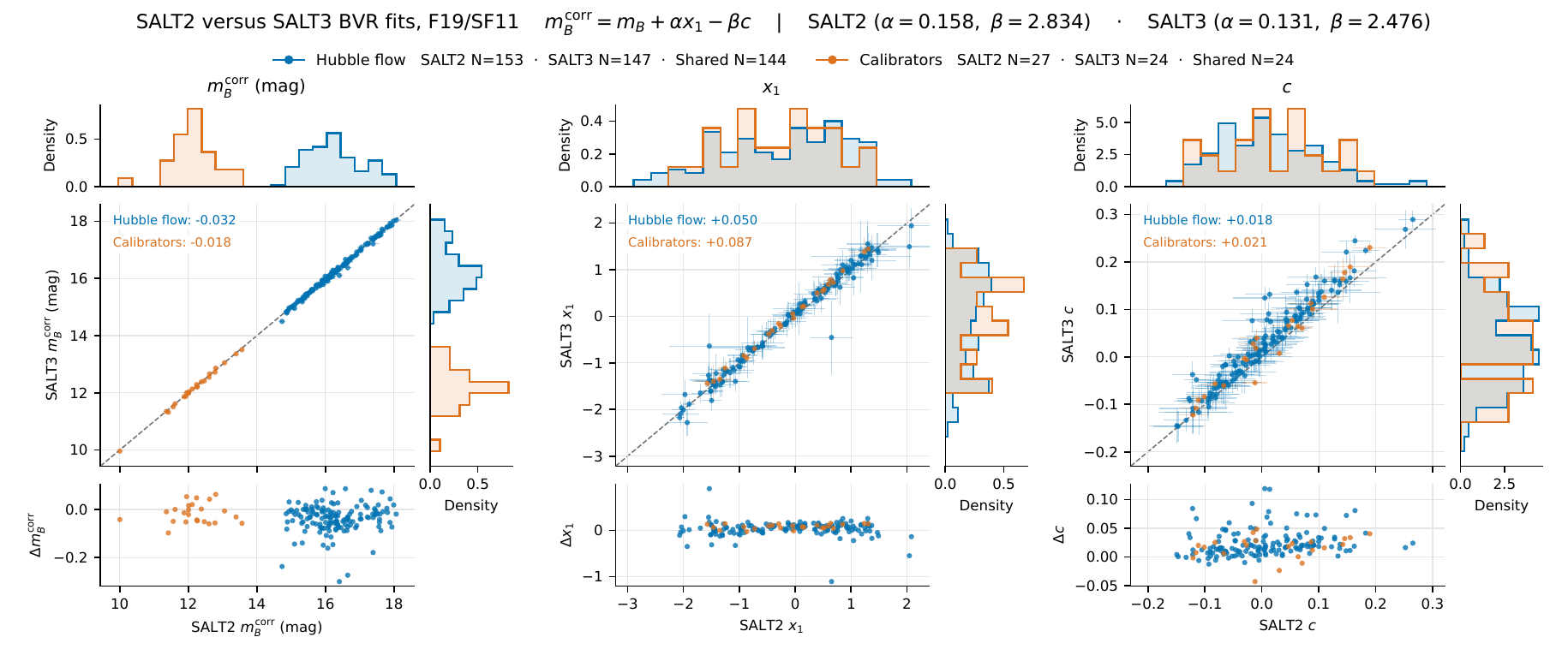}
\caption{Scatter plot of the standardized peak magnitude ($m_B^{\rm corr}$) for the calibrator (orange) and Hubble flow (blue) for the fiducial case and the case whether the underlying model is SALT3 (left). The same scatter plot for $x_1$ (middle) and $c$ (right) is also shown. The individual histogram distributions are shown on the top and right of each panel and the bottom subpanel shows the residuals. 
The inset label shows the difference between the two cases for each of the three parameters, for both the calibrator and the Hubble flow. We can see that the standardized $m_B$ has a small difference which shows as a small difference in $H_0$.}
\label{fig:salt2_wavecov}
\end{figure*}

\subsubsection{Milky Way Extinction}
\label{ssec:mwdust}
For all lightcurve fits, independent of the model, the SN~Ia photometry in each observed filter needs to be corrected for the absorption $A_\lambda$, i.e. the absorption in a given waveband  due to Milky Way dust. $A_\lambda = R_\lambda \cdot E(B-V)$, where $R_\lambda$ is derived from the assumed dust law and its slope $R_V$ and $E(B-V)$ is drawn from a dust map of the Milky Way for the SN's line of sight (LoS). 
Typically, this assumes a dust law from \citet{1989ApJ...345..245Cardelli} or \citet{1999PASP..111...63Fitzpatrick}, however, much work has been done in the field to improve the dust law since, e.g. in \citet{2019ApJ...886..108Fitzpatrick} (hereafter, F19). For an F19 dust law, we test the impact of the MW dust map. 
The default dust map, used in both low- and high-$z$ cosmological analysis, for getting the color excess in the LoS to an SN is \citet{Schlafly2011}. Additional, independent constraints on the dust map are provided by various sources \citep{Planck2014dust,Green2019}. We also test how this change affects our final inference.

Correcting for dust from any source, e.g. host galaxy, Milky Way or intergalactic, needs to assume a functional form for the absorption as a function of wavelength. Milky Way extinction corrections are commonly based on one of three families of empirical extinction laws. \citet{1989ApJ...345..245Cardelli} introduced the first unified analytic prescription spanning the IR through the UV, parameterized solely by the total-to-selective ratio $R_V$. Although simple and widely adopted, CCM89 enforces a rigid one-parameter family of curve shapes and does not fully capture observed variations in the UV bump, far-UV rise, or optical–NIR curvature.

\citet{1999PASP..111...63Fitzpatrick} revised the Milky Way extinction curve using improved data and a smoother functional form. F99 preserves the use of $R_V$  but allows more flexibility than CCM89 and provides a better match to typical sightlines, particularly in the optical/NIR. As a result, F99 has become the standard choice for most modern photometric extinction corrections.
More recently, \citet{2019ApJ...886..108Fitzpatrick} used a much larger, higher-quality dataset to derive an extinction law that no longer assumes a strict one-parameter ($R_V$) family. F19 allows the UV bump strength, far-UV slope, and optical curvature to vary semi-independently, providing a markedly better fit to the diversity of Milky Way sightlines. While more complex to implement, F19 is generally the most accurate option for high-precision or UV-sensitive work.

Computing the $A_\lambda$ requires an estimate of the $E(B-V)$. There are detailed maps of the extinction in the Milky Way using several independent methods and data sources. While the SN~Ia light is typically dereddened with the SF11 map, there are other methods, e.g. dust emission from the Planck satellite \citep{Planck2014dust} and stellar reddening from the Gaia satellite \citep{Green2019}. 
Here, we summarize the different dust maps. 

{\bf SF11}: The most commonly used map for MW extinction. It uses the Sloan Digital Sky Survey (SDSS) for spectra of stars and recalibrates the coefficients from \citet{1998ApJ...500..525Schlegel}, a map that had $E(B-V)$. They use the SEGUE stellar parameter pipeline \citep{2008AJ....136.2022Lee} to obtain the temperature, metallicity, and gravity of
each of these stars using a variety of methods, including ones
that are independent of the observed colors of the star. The difference between the observed colors and intrinsic
colors is used as a measurement of reddening to each star. 

{\bf Planck}: Planck observes thermal emission from dust grains at sub-millimetre wavelengths.
From those observations, it can model a dust optical depth $\tau_{X}$ where $X$ is the frequency of the sub-mm observation in GHz. To convert the $\tau_X$ to an $E(B-V)$ \emph{Planck} calibrates the dust map to SF11 in regions where both are reliable, i.e. high galactic latitudes, where the dust is optically thin, the temperature variations are small, and the SF11 data are accurate. While the Planck dust map zero point is tied to SF11, Planck provides a physically different, complementary view of dust — one that works where optical methods fail, and gives more uniform, full-sky coverage. This more uniform coverages makes the \emph{Planck} map more advantageous over SF11 since optical reddening maps are not very accurate in regions of sparse stellar sampling (galactic poles), high extinction or crowding. We, therefore, test the impact of replacing the SF11 map with the \emph{Planck} map.

Other dust maps are available for getting the $E(B-V)$ in the LoS. While the Planck map has notable advantages over the SF11 reddening map, both the maps have only 2-dimensional information. \emph{Bayestar} \citep{Green2019} is constructed using multi-wavelength data to make a 3-D map. Compared to SF11, it has a significantly larger number of stars, i.e. millions compared to thousands. \emph{Bayestar} uses a hierarchical Bayesian model to connect the sightlines. However, as Bayestar is not full sky and we would, therefore, be pre-selecting the SN~Ia sample to overlap with the dust map, we do not evaluate the alternate case with a BayeStar map. 
Hence, for the MW dust there are two options SF11 or Planck.

\subsection{Peculiar Velocities}
\label{ssec:pec_vel}

We test the impact of corrections from peculiar velocities on the inferred value of $H_0$. The first step, independent of which velocity correction model is used, is to transform heliocentric frame velocities to the CMB frame. We transform heliocentric redshifts to the CMB frame ($z_{\rm CMB}$), using the multiplicative function of $z_{\rm CMB}$, $z_{\rm sun}$ where $z_{\rm sun}$ is the peculiar motion of the sun. Therefore,  $z_{\rm CMB}$ is inferred from the expression
\begin{figure}
    \centering
    \includegraphics[width=0.5\textwidth]{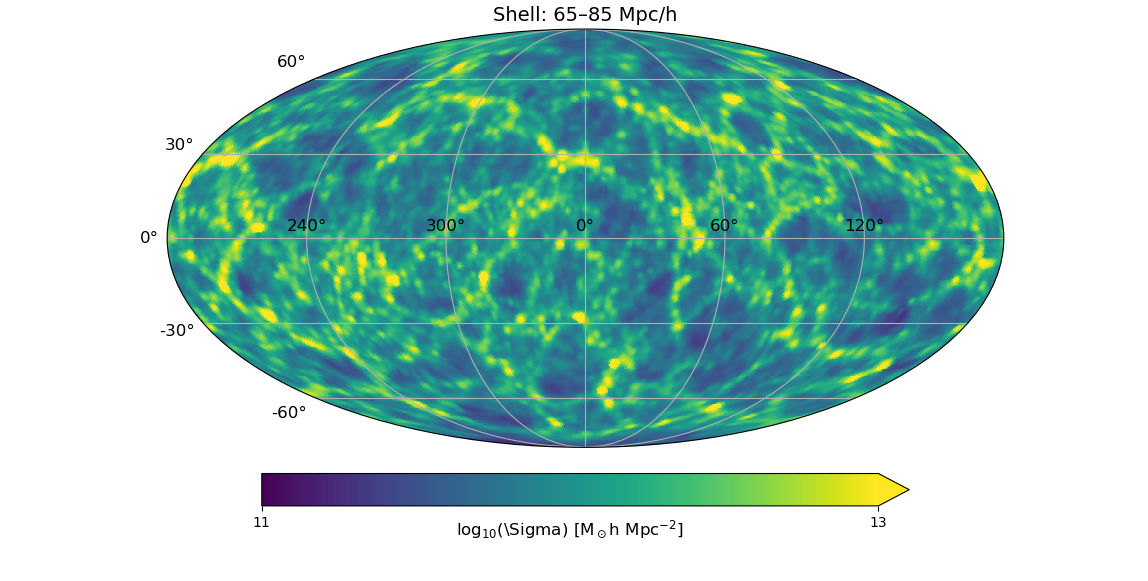}
    \caption{Velocity field from the \texttt{Manticore} project in the 65-85 $h^{-1} {\rm Mpc}$ shell. We show one of the MCMC realizations here as an illustration}
    \label{fig:shell_pv}
\end{figure}
\begin{equation}
z^{X}_{\rm CMB} = \frac{(1+z_{\rm Hel})}{(1 + z_{\rm Sun})} - 1
\label{eq:zcmb_trans}
\end{equation}
as discussed in \citet{Carr2021}.  
 Even though our Hubble-flow sample is at low-$z$ ($z \lesssim 0.1$) we transform to CMB frame using equation~\ref{eq:zcmb_trans}.
The CMB frame redshifts are corrected for peculiar velocities using models of the local large scale structure. This can be done from two routes. First is reconstructing the velocity field from the galaxy number density, under various assumptions, and secondly is using distance measurements to nearby galaxies, e.g. via the Tully-Fisher relation \citep{2023ApJ...944...94Tully}. We describe the different approaches and the models used in our work, namely 2M++ and Manticore. 

\subsubsection{2M++}
To correct observed supernova redshifts for the impact of large-scale structure, we employ the peculiar–velocity field reconstructed by \citet{Carrick2015} from the 2M++ galaxy redshift compilation. The 2M++ catalog combines redshifts from 2MRS, SDSS, and 6dF, achieving $>$90 per cent sky coverage to a K-band limit of $K < 14$ and extending to $\sim$ 200 h$^{-1}$ Mpc, which is consistent with the redshift distribution of our Hubble-flow sample. \citet{Carrick2015} construct a luminosity-weighted overdensity field from this dataset, applying completeness corrections, a self-consistent treatment of redshift-space distortions, and smoothing with a Gaussian kernel of 5 h$^{-1}$ Mpc. Assuming linear perturbation theory within a $\Lambda$CDM framework, the density field is converted into a coherent three-dimensional peculiar-velocity field by solving the linearized continuity equation. The growth rate of structure is constrained through a joint fit to the reconstructed flow and independent peculiar-velocity measurements (including SNe Ia and Tully–Fisher distances), yielding $f\sigma_8$ = 0.431 $\pm$ 0.021 and anchoring the amplitude of the predicted velocities.

The resulting model captures the dominant gravitational influences within the nearby universe—most notably infall toward Virgo and Hydra–Centaurus, outflow from the Local Void, and the large-scale streaming toward the Shapley Concentration—and provides robust predictions for the line-of-sight peculiar velocity out to 250 h$^{-1}$ Mpc. For cosmological distance-redshift analyses, including Hubble-diagram work with Type Ia supernovae, the 2M++ flow model enables a consistent conversion from observed redshift to the underlying cosmological redshift by subtracting the model-predicted line-of-sight velocity contribution

\subsubsection{Manticore}
As an alternative to the 2M++ model, we correct the redshift using the peculiar velocity model from the \texttt{Manticore} project \citep[Figure~\ref{fig:shell_pv} and][]{Mcalpine2025}. They are a suite of Bayesian constrained simulations, fitting a physical structure formation algorithm to the 2M++ data using the \texttt{BORG} algorithm \citep{Jasche2019}. While the input galaxy catalog is the same as the \citet{Carrick2015}, hence, the two prescriptions for peculiar velocity corrections are not entirely independent, there are a number of differences. 

\texttt{Manticore} moves beyond linear theory to a non-linear gravitational solver, with a refined galaxy bias model and physically-informed priors.  The non-linear forward modeling is essential for mapping between the density and velocity fields at scales of e.g., clusters and filaments. \texttt{Manticore} uses the Comoving Lagrangian Acceleration (COLA) method to evolve the initial conditions non-linearly to present day. To account for galaxies being a biased tracer of the matter density field, they use a non-linear, positive-definite local bias model. It maps the matter density to galaxy counts using a sigmoid-truncated double power law. The motivation is that galaxy formation is suppressed in low-density regions, follows a power-law-like relation over intermediate densities, and may change slope in high-density regions due to effects such as quenching or feedback. 
The model confirms it's spatial and dynamical fidelity by reproducing the
spatial distribution, mass hierarchy, and velocity fields of observed
cosmic structures. It reconstructs the full 3D matter density map and it's history. 

In addition to the improved physics, \texttt{Manticore} provides a full Bayesian posterior distribution over 80 realizations, allowing for a better uncertainty quantification. 

\begin{figure*}
    \centering
    \includegraphics[width=\textwidth]{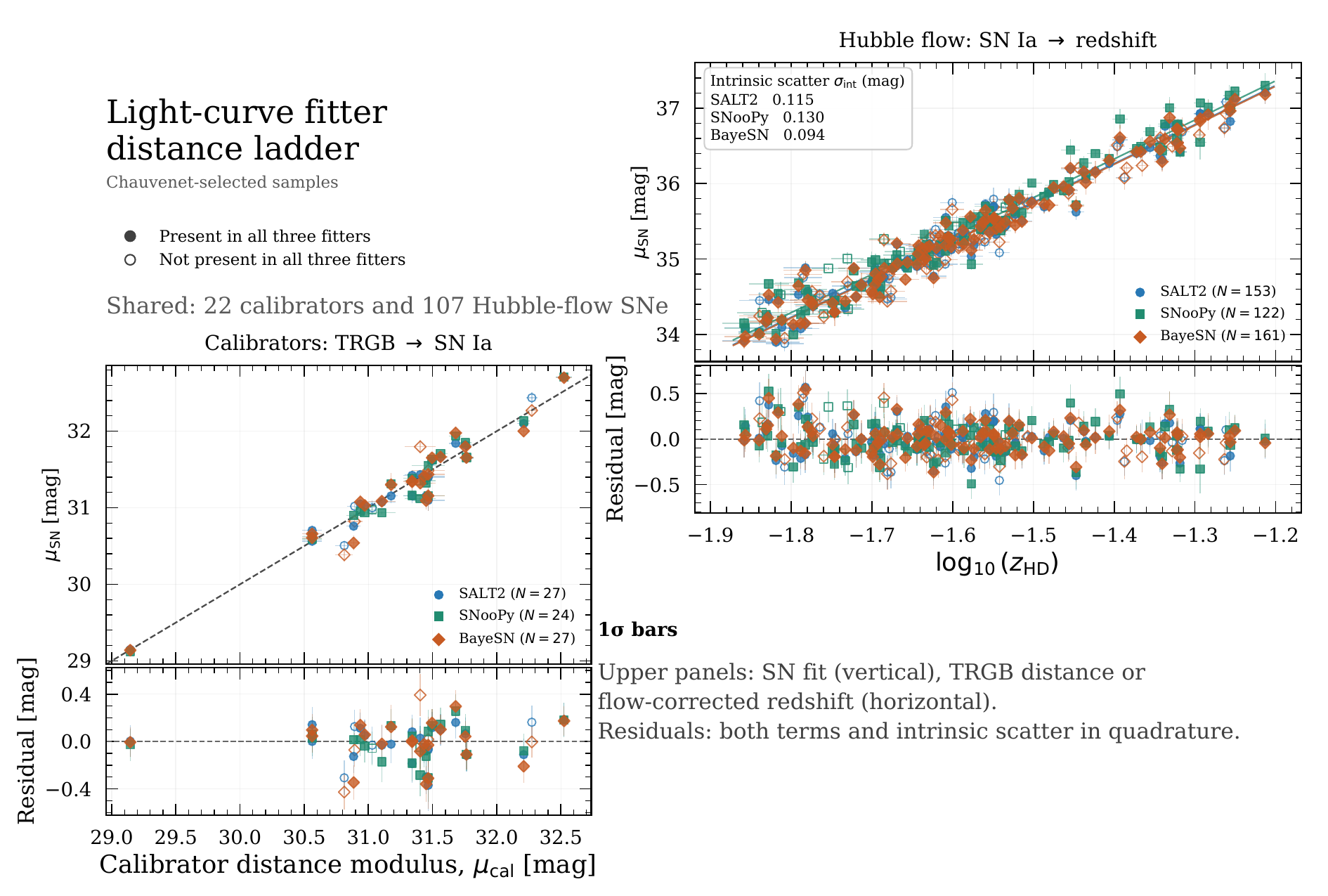}
    \caption{The distance ladder for the three different lightcurve models used in this analysis. The left panel shows the calibrator objects with the primary distance from TRGB on the x-axis and the SN distance on the y-axis. The SN distance is scaled by the $M$ offset to have all three prescriptions on the same numerical scale. The right panel is the Hubble-flow sample for each of models, the SN distance is plotted against the logarithm of the redshift. The final Hubble-flow sample is in the range $0.015 < z < 0.06$. }
    \label{fig:dist_ladder_lcfits}
\end{figure*}

Therefore, the three cases are none, 2M++. Manticore.

\subsection{Selection Effects}
Even after standardization, SNe~Ia have a dispersion in their peak luminosity. The samples are, therefore, subject to selection effects, e.g., due to the magnitude limits of the observing programs, also known as the Malmquist bias \citep{1922MeLuF.100....1Malmquist}, since we expect that the fainter SNe would become undetectable before brighter ones for the same limiting magnitude. These are often modeled using a framework for ``bias correction" that depends on the SN~Ia properties \citep{2007PhRvD..75j3508Kunz,2016ApJ...822L..35Scolnic} as well as their hosts in some cases.
Our goal is to construct a Hubble-flow sample for which the inferred intercept is minimally dependent on an explicit selection-bias model. We, therefore, impose survey-dependent redshift limits chosen from the stability of the fitted SN population parameters. This choice sacrifices sample size, but it makes the resulting $H_0$ estimate less sensitive to uncertain discovery and spectroscopic selection functions. The residual sensitivity to the adopted limits is then quantified by perturbing the maximum redshift ($z_{\rm max}$) cut. 
 We determine, for each Hubble-flow subsample, a $z_{\rm max}$ beyond which we do not include in the sample. This is determined from the distribution of the lightcurve parameters - ($x_1$, $c$), ($\theta$, $A_V$) and ($s_{\rm BV}$, $E(B-V)$) in redshift bins with spacing of $\Delta z = 0.01$. We take the $z_{\rm max}$ to be the redshift at which the parameter distribution in a given bin to not be drawn from the same parent population as the reference sample to be $p < 0.05$ \citep[e.g., see][]{Hayes_2025}. 
We get $z_{\rm max, CSP}$, $z_{\rm max, CfA}$ and $z_{\rm max, Found}$ of 0.03, 0.03, 0.06. The systematic error from this effect is quantified by perturbing the maximum redshift by 0.005 higher and lower than the $z_{\rm max}$. 

\section{Lightcurve parameter Fits}
\label{sec:lcfit_results}

We analyse the difference in the inferred lightcurve parameters under the different assumptions of the systematics categories. We only focus on the systematics that impact the SN~Ia lightcurves and not the redshifts, e.g. peculiar velocity corrections - which is tested in section~\ref{sec:infer_h0}. Furthermore, we focus this section on the family of SALT SEDs and subsequent analysis assumptions as comparing between lightcurve fitters would not be a ``like-for-like" comparison. Therefore, we focus the section on comparing $m_B$, $x_1$, $c$ (see Figure~\ref{fig:salt2_wavecov} for correlation between the fitted parameters). This section is focussed on the SNe that pass the sample selection criteria in section~\ref{sec:sample}. We emphasize that the aim of the comparison is to test the average shift in the SALT parameters. This is intentionally not separated to calibrator and Hubble-flow SNe to prevent unintentionally learning the direction of the $H_0$ shift. The shifts reported are the median pairwise difference of the matched sample. 

\subsection{SED model for fitting}
\label{ssec:lcfitter_param}
For our fiducial case with SALT2, SF11 and no-$i$ wavelength coverage we find 27 calibrator and 153 Hubble-flow SNe passing the selection criteria in section~\ref{sec:sample}.
We compare the lightcurve parameter distribution for SALT2 and SALT3 with no-$i$ wavelength coverage and SF11 dustmap. 

SALT3 retains 24 calibrators and 147 Hubble-flow SNe. The three fiducial calibrators absent from the SALT3 sample are SN 1981B, SN 2011iv and SN 2021rhu. For our comparison we use the entire distribution of SNe~Ia that passed either fitter's selection (the correlation is shown in figure~\ref{fig:salt2_wavecov}).

For SALT3, compared to the fiducial case, the median $m_B$ shift by +0.007 mag, $x_1$ by +0.057 and $c$
by +0.024 mag. During the analysis, we record the shifts and their directions without checking whether the shifts are dominated by the calibrators or the Hubble flow. This is so that the relative change in the parameters between the calibrators and the Hubble flow is not known, as that can indicate the shift in direction of $H_0$ and subconsciously bias the choice of analysis variants and which variant is considered fiducial. 
Similarly, for Dovekie there are 24 calibrators and 145 Hubble-flow SNe and the median $m_B$ shift by -0.013 mag, $x_1$ by +0.015 and $c$
by +0.018 mag.  


\subsection{Wavelength Coverage}
We compare the SALT2 parameters inferred for the no-$i$ and with-$i$ wavelength coverage cases. We find that 27 calibrators and 152 Hubble-flow objects pass the selection criteria. There is discussion in the literature about whether SALT2 can fit the $i$-band and therefore has been omitted from certain sample studies \citep{Foley2018,Jones2019,Dhawan2022}. 
This could be due to the model not capturing the diversity in the $i$-band, e.g. the variation in the second maximum timing and strength \citep{1996AJ....112.2438H,2001AJ....122.1616K,Folatelli2010}. We, therefore, also compare to the SALT3 and Dovekie model using the with-$i$ wavelength coverage. 

The median $m_B$ change by 0.008 mag compared to the fiducial case while $x_1$ changes by -0.0035 and $c$ by -0.0002 mag. When using SALT3 as the underlying model the shifts are $m_B = +0.019$ mag $x_1 = +0.06$ and $c = +0.023$ mag and  $m_B = -0.008$ mag $x_1 = +0.034$ and $c = +0.016$ mag when using Dovekie as the underlying model. 
From the above, we can see that the total difference in the $m_B$ and $x_1$ appears not to be very high, however, the shift in $c$ is significant. However, as these are median shifts across both rungs, at this stage, they cannot be translated to a shift in cosmology, we explore that in section~\ref{sec:infer_h0}.


\subsection{Galactic Dust Extinction}
The implications of the Milky Way dust map is discussed in section~\ref{ssec:mwdust}. We use two separate dust maps, SF11 and Planck.  The fiducial case uses the SF11 dust map and the alternate case uses the Planck dust map, both have an underlying SALT2 SED. 
We find that the median $m_B$ changes by -0.045 mag $x_1$ by -0.0005 and $c$ by -0.012 mag. It is unsurprising that the difference in the extinction map does not change the lightcurve shape as much as either the color or the peak magnitude. 

\begin{figure*}
    \centering
    \includegraphics[trim = 20 0 40 10,width=\textwidth]{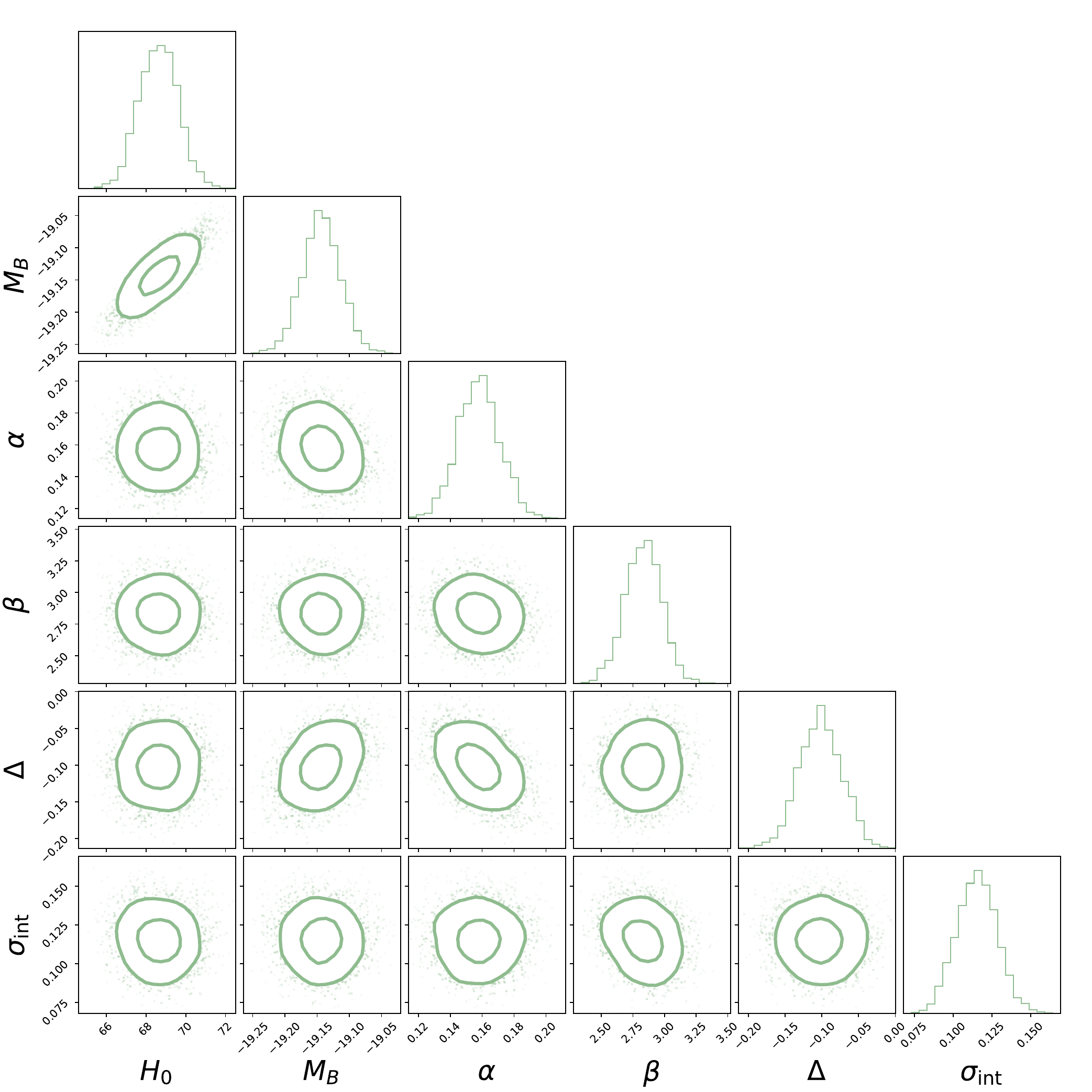}
    \caption{Correlation plot of the parameters fitted in our analysis. $H_0$ and $M$ are fitted with the SN~Ia nuisance parameters i.e. the width-luminosity and color luminosity relations, i.e. $\alpha$, $\beta$ respectively. We also fit for the host galaxy mass step $\Delta$ and the intrinsic scatter, $\sigma_{\rm int}$, for the fiducial case in the analysis. While $H_0$ and $M$ are correlated as expected, there is no correlation between $\alpha$ and $\beta$. however, $\alpha$ and $M$ are correlated with $\Delta$.}
    \label{fig:h0_1d_dist}
\end{figure*}
\input{tables/prior_cosmofit}
\section{Inference of $H_0$}
\label{sec:infer_h0}
We describe the procedure for inferring $H_0$ from the SNe~Ia in this section. 

We obtain the distance modulus, $\mu$, from the  calibrator and the Hubble-flow sample as given by 
\begin{equation}
\mu = m_B^{*} + \Delta_{\rm host}- M_B = 5 \log D_L + 25
\label{eq:distmod}
\end{equation} 
for the luminosity distance $d_L$ measured in Mpc. Here, $m_B^{*} = m_B + \alpha x_1 - \beta c$ is the standardized peak $B$-band luminosity. $\Delta_{\rm host}$ is the host galaxy property, which we also simultaneously infer with the other parameters. As discussed in section~\ref{ssec:hosts}, we use global stellar mass as the fiducial case and the local color as an alternate host property. We make a simple step function selection but test the sensitivity using the 16th to 84th percentile region to draw realizations and refit the data for $H_0$. We emphasize that while the formalism is written in terms of the SALT model parameters, it is the same for each of the other two models tested in this work. We explicitly write the distance expression for \texttt{SNooPy} as 

\begin{equation}
    \mu = m_X - P^{N} (s_{\rm BV} - 1) - R (B-V) + \Delta_{\rm host} - M_B 
\end{equation}
where $(B-V)$ is the pseudo-color, i.e. the difference between the peak $B$ and $V$ band magnitudes.
For \texttt{BayeSN}, the lightcurve fitter itself returns a value of $\mu$ \citep[e.g., see][]{2023MNRAS.524..235Dhawan}
this is applicable to any of the SN models tested in this work, e.g. for \texttt{BayeSN} $m_B^{*}$ can be replaced with $\mu_{\rm SN}$  or $x_1$, $c$ replaced with $s_{\rm BV}$, $E(B-V)$ for SNooPy \citep[e.g.,][]{Burns2018}. 

To be agnostic of the specific energy densities assumed in the cosmological model we used a kinematic expression for the luminosity distance-redshift relation,
with
\begin{multline}
d_L(z) = \frac{cz}{H_0} [1+\frac{(1-q_0)z}{2} \\ - \frac{(1 - q_0 - 3
q^2_0 + j_0)z^2}{6} + \mathcal{O}(z^3) ]
\label{eq:klumdist}
\end{multline}

and we fixed $q_0 = -0.55$ and $j_0 = 1$. This is a valid expansion of the luminosity distance in terms of the first, second and third derivatives of the scale factor $a$ as the Hubble-flow sample is at low-$z$ ($z < 0.1$), in the quasi-linear part of the Hubble diagram.

In estimating $H_0$ from SN~Ia it is traditional to rewrite
equations~\ref{eq:distmod}
and \ref{eq:klumdist} as
\begin{equation}
\mathrm{log}\, H_0 = \frac{M_B + 5a_B + 25}{5},
\label{eq:h0}
\end{equation}
where $M_B$ is constrained by the calibrator sample and $a_B$ is the
``intercept of the ridge line'' that can be determined separately from the
Hubble-flow sample. Ignoring higher order terms, the intercept is given by

\begin{multline}
a_B = \log cz + \log [1+\frac{(1-q_0)z}{2} \\ - \frac{(1 - q_0 - 3 q^2_0 + j_0)z^2}{6}] - 0.2 m_B.
\label{eq:intercept}
\end{multline}
We assume the standard $q_0 = -0.55, j_0 = 1$. 
We introduced $\sigma_{\rm int}$ as a nuisance parameter that is to be constrained by the
data and marginalized over. We assumed that the intrinsic scatter is a property
of the supernovae, independent of whether an object is in the calibrator
sample or the Hubble-flow sample. In this case the full uncertainty for a given
calibrator object $i$ is
\begin{equation}
\sigma_{M,i}^2 = \sigma_{{\rm fit},i}^2 + \sigma_{{\rm calib,}i}^2 +
\sigma_{\rm int}^2
\label{eq:calibunc}
\end{equation}
where the $\sigma_{{\rm fit},i}$ is the uncertainty on the SN lightcurve fit from the empirical model and $\sigma_{{\rm calib,}i}$ is the external uncertainty from the primary calibrator distance. For the SALT and SNooPy models the $\sigma_{{\rm fit}, i}$ is a function of the standardization parameters, which are marginalized over when fitting for $H_0$. $\sigma_{\rm int}$ is the intrinsic scatter which is marginalized over in the inference, and is a single parameter for the entire sample.
and the total uncertainty for a Hubble-flow object $k$ is
\begin{equation}
\sigma_{m,k}^2 = \sigma_{{\rm fit},k}^2 + \sigma_{z{\rm ,mag,}k}^2 +
\sigma_{{\rm pec,mag},k}^2 + \sigma_{\rm int}^2.
\label{eq:hflowunc}
\end{equation}

Here, the $\sigma_{\rm fit,k}$ and $\sigma_{\rm int}$ refer to the same quantities as in the case of the calibrator sample. For the Hubble-flow sample   $\sigma_{{\rm z,mag},k}$ is the measurement error on the redshift and $\sigma_{{\rm pec,mag},k}$ is the peculiar velocity uncertainty in magnitudes
\begin{equation}
\sigma_{z{\rm ,mag}} \approx \frac{5}{\ln 10}\frac{\sigma_z}{z} 
\quad \mbox{and} \quad
\sigma_{\rm pec,mag} \approx \frac{5}{\ln 10}\frac{\sigma_{\rm pec}}{cz}
\label{eq:pecv}
\end{equation}
and adopt $\sigma_{\rm pec}$ = 250 km s$^{-1}$.
The likelihood for our inference is 
\begin{equation}
    -2 ln \mathcal{L} = \chi^2 +  {\rm ln\, det (C)} + {\rm ln 2 \pi}
\label{eq:likelihood}
\end{equation}
wherein the $\chi^2$  is expressed as 
\begin{equation}
    \chi^2 = \Delta^T C ^{-1} \Delta
\label{eq:chisq}
\end{equation}

where $\Delta = \mu_{\rm SN} - \mu_{\rm TRGB}$,  $\mu_{\rm TRGB}$ being the calibrator distance to the host galaxy for the calibrators and $\Delta = \mu_{\rm SN} - \mu_{\rm th}$, $\mu_{\rm th}$ being the redshift distance for the Hubble-flow sample. 
For host galaxies with more than one SN, to not artificially reduce the host error (since there's only one TRGB distance even though there is more than one SN), we scale the uncertainty - i.e. $\sigma_{\rm calib}$ by the square root of the number of SNe, $\sqrt{N_{\rm SN}}$. This impacts four galaxies, i.e., N1316 (SN1980N,SN1981D,SN2006dd), N1404 (SN2007on, SN2011iv), N1448 (SN2001el, SN2021pit), N5643 (SN2013aa, SN2017cbv) hosting nine SN~Ia.  This is a simplified prescription for the analysis, however, we test how much this impacts $H_0$ in Section~\ref{ssec:sample_select_discuss}
The covariance matrix, $C$ is diagonal with the values for the elements given by equations~\ref{eq:calibunc} and~\ref{eq:hflowunc} for calibrators and the Hubble-flow, respectively. 
We use a Chauvenet criterion to remove outliers which removes:  SN2008Z, PS15akf, PSNJ0309425, SN2016aqt and none of the calibrators. 

We infer the best fit parameters from the data using a nested sampling software \texttt{dynesty} \citep{Speagle2020} with 1000 live points and a tolerance of dlogZ (where $Z$ is the Bayesian evidence) of 0.05. For more details on the algorithm and motivation for using it with the number of dimensions in our inference, we point the interested reader to \citet{2009MNRAS.398.1601Feroz,2013AIPC.1553..106Feroz,2015MNRAS.450L..61Handley,2015MNRAS.453.4384Handley}. Parameter priors are uniform and summarised in Table~\ref{tab:prior_cosmo}.

The fiducial $H_0$ inference along with the parameters fitted in the nested sampling are shown in Figure~\ref{fig:h0_1d_dist}. We find the well-known correlation between $H_0$ and $M_B$ such that higher values of $H_0$ correspond to fainter $M_B$ and vice-versa. We find that while $\alpha$ and $\beta$ are not correlated ($r=-0.14$) $\alpha$ is weakly anti-correlated with $\Delta$, the mass step ($r = -0.44$). This correlation suggest that a shallower width-luminosity relation can be compensated for with a smaller amplitude of the mass step. 
One of the key aims of this work is to test the sensitivity of $H_0$ to various assumptions in the inference. We subdivide that into four categories, the first is the alternate lightcurve inference tools, which we term as ``model frameworks", the second ``analysis selection" cases defined in section~\ref{ssec:analysis} which includes the differences in the assumptions at the lightcurve-fitting level, as defined in section~\ref{sec:systematics}. The third is the sample selection cases and the fourth is different peculiar velocity models. For this category we infer $H_0$ from well defined subsamples. Finally, we also test the impact of the peculiar velocity models (as described in section~\ref{ssec:pec_vel}) on the inferred $H_0$. Our fiducial value for $H_0$ is 68.65 $\pm 0.98$ \kmsmpc. 
We conduct a few sensitivity tests for the goodness of fit selection. Firstly, we test a fixed region of $\chi_\nu$ between 0.5 and 2. This only changes $H_0 = 0.04$ \kmsmpc. Furthermore, if we do not make a goodness of fit selection and instead only use the zero error floor case for all the objects which pass the other criteria, it shifts $H_0$ by 0.36 \kmsmpc. If we use the zero error floor for the exact same 27 calibrator and 153 Hubble-flow sample, $H_0$ only changes by 0.23 \kmsmpc. A fixed non-zero error floor from 0.01 to 0.05 mag changes $H_0$ by -0.285, +0.347, +0.3, +0.084, +0.046 \kmsmpc for each of the error floor values, respectively. This is within half the statistical error in our analysis. We retain our fiducial case of the optimised error floor since it is a priori justified.

\begin{figure*}
    \includegraphics[width=.9\textwidth]{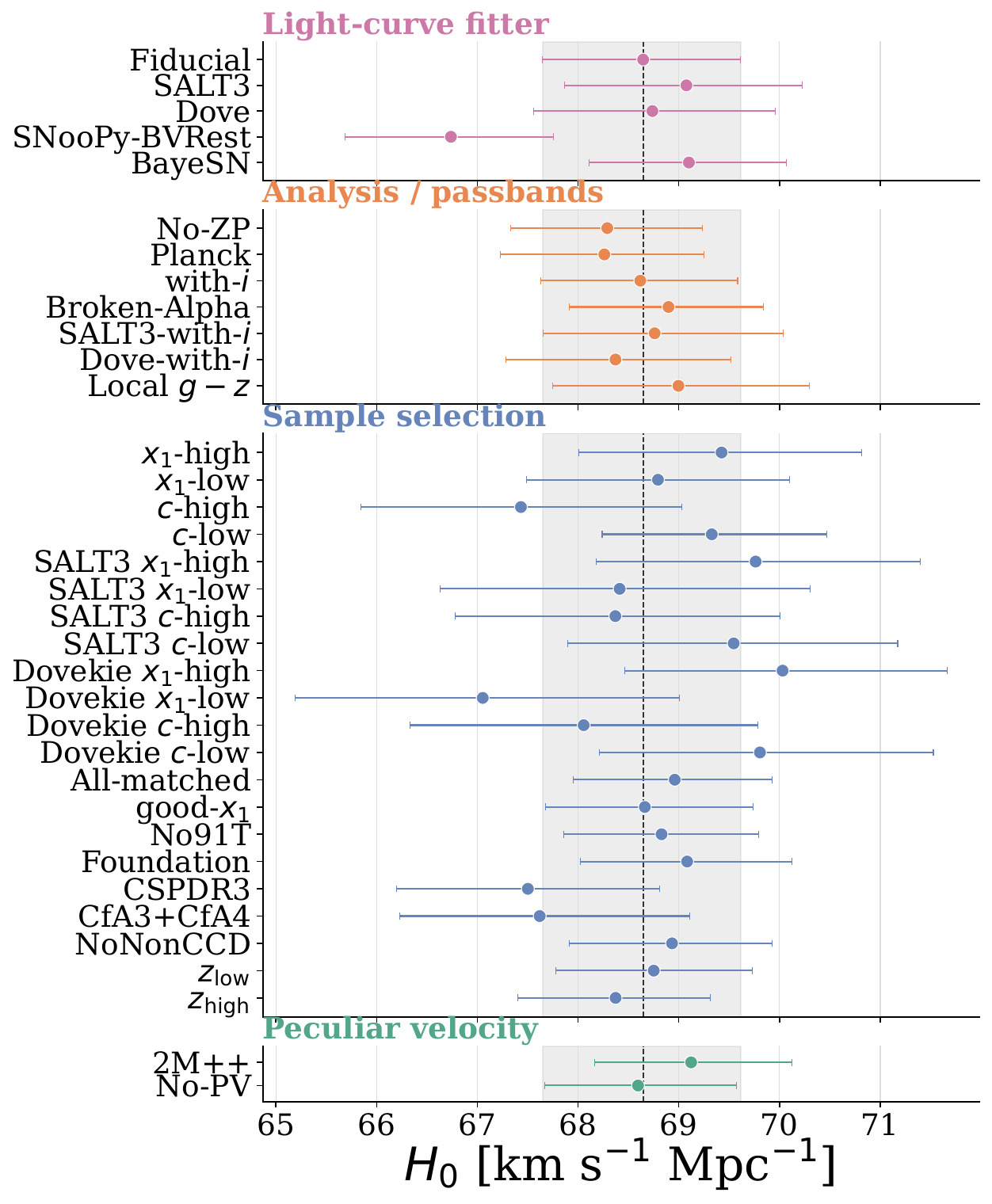}
    \caption{$H_0$ inferred from the 35 variants tested in this work. The variants are divided into four categories (see Section~\ref{sec:infer_h0}), namely model framework (pink), analysis variation (orange), sample selection (blue), peculiar velocity (green). The total systematic error is the quadrature sum of the four categories.}
\label{fig:h0_sys_summary}
\end{figure*}

Our statistical model for inferring $H_0$ is simple, we test the impact of using a model takes a more hierarchical approach, wherein for $N$ SNe it fits for 3 $\times$ N + 5 parameters. Each observation of an SN $m_B$, $x_1$, $c$ is a realization from true, latent parameters $m_{\rm B, true}$, $x_{\rm 1, true}$ and $c_{\rm true}$, as used to infer the standardization ($\alpha$, $\beta$, $\Delta$) in \citet{2025A&A...694A...4Ginolin,2025A&A...695A.140Ginolin}. For this we use the package \texttt{standax}\footnote{https://github.com/mginolin/standax}, modify it to include the absolute calibration and $H_0$. We find a very small change in $H_0$ of only 0.19 \kmsmpc. As this change is very small, for simplicity, we continue to use the model defined above. A summary of the resulting $H_0$ values is provided in Section~\ref{fig:h0_sys_summary} and Table~\ref{tab:h0_variants}. 

\subsection{Model Framework Selection Cases}
The first group of variants includes different model to fit the lightcurve. These can be divided into different variants of the SALT SED model and other fitting models that are not part of the SALT family. 
\subsubsection{Alternate SALT models}
\label{sec:sssec_salt_h0}
We fit for $H_0$ after altering the underlying salt model and with the appropriate filter functions and zero points correction for the given salt model. For SALT2 and SALT3 we use the fragilistic zeropoints and filters \citep{2022ApJ...938..111Brout} and for Dovekie, the associated filter functions and zeropoints from \citet{Popovic2025}. 
The difference in $H_0$ between SALT2 and SALT3 the two cases is 0.43 $\,\,{\rm km\,s^{-1}\,Mpc^{-1}}$. As noted in section~\ref{ssec:lcfitter_param}, there are slight differences in the final sample of SNe that pass the cuts when analysed using SALT2 and SALT3 respectively. We test what the difference is if we match both the Hubble-flow and calibrator samples such that they pass the cuts for both the SALT2 and SALT3 analyses. This leads to a total of 3 calibrators and 7 Hubble-flow SNe being dropped. The difference in the two analyses when inferring $H_0$ with the sample in common is 0.4 $\,\,{\rm km\,s^{-1}\,Mpc^{-1}}$. 
For SALT2 and Dovekie, the difference is 0.09 \kmsmpc. We find that with the fiducial set of filters, i.e. no $i$-band there is not a significant shift between the salt fitters. 

\subsubsection{Non-SALT model frameworks}
Along with three different SALT models, we infer the SN~Ia lightcurve parameters and distances with  SNooPy and BayeSN. To test the impact on $H_0$, we run the $H_0$ inference framework similarly on the  SNooPy and BayeSN fits. As BayeSN returns a distance as opposed to a set of lightcurve parameters to standardize the peak magnitude with, we infer only $H_0$, $M$, $\sigma_{\rm int}$ \citep[see also,][]{2023MNRAS.524..235Dhawan}. 
As described in section~\ref{ssec:snoopy}, we fit with the BVRest case and find a shift of 1.65 \kmsmpc. Internally within \texttt{SNooPy} we test the impact of the  $s_{\rm BV}$ upper limit, as there are objects with $s_{\rm BV} > 1.2$ that pass the cut for SALT fitter but not for \texttt{SNooPy}. The difference in $H_0$ between the two \texttt{SNooPy} cases is 0.17 \kmsmpc, which shows that the upper limit on $s_{\rm BV}$ does not impact the analysis. Similarly if we restrict to $s_{\rm BV} < 1.1$ we get a shift in $H_0$ of 0.38 \kmsmpc lower. We, therefore, stick to the limit where the template is well defined, i.e. $s_{\rm BV} < 1.2$. 
The difference between the native sample BayeSN inference and SALT2 is 0.45 \kmsmpc. The comparison of the fiducial case with non-SALT distance ladders is shown in Figure~\ref{fig:dist_ladder_lcfits}.


\subsection{Analysis Selection Cases}
\label{ssec:analysis}
In this section, we explore how the assumptions in the lightcurve analyzes are impacting the final $H_0$ measurement. Each subcategory is described in a subsection.

\subsubsection{Filter Functions and Zero points}

We infer $H_0$ with the same procedure using the SALT2 fits with no zeropoint correction and the SALT2 fits with zeropoints corrected using the fragilistic calibration network \citep{2022ApJ...938..111Brout}. We also use the Fraglistic zeropoints for the SALT3 fits in this work. In section~\ref{sec:sssec_salt_h0}, we tested how much $H_0$ shifts between the SALT2, fragilistic calibrated framework and the Dovekie framework. As an extreme stress test we use the SALT2 framework with and without a zeropoint correction to each filter in the fit.

For SALT2 we find that there is a shift of $\Delta H_0 = 0.36$ \kmsmpc between the case with no zeropoints and fragilistic zeropoints. We note that as our approach is an extreme limit, we expect that the shift will be slightly larger than previous studies \citep[e.g.][]{Brownsberger2023}, wherein the authors simultaneously infer inter-survey {\it gray} offsets and $H_0$ and find a shift of $\sim 0.20$ \kmsmpc. 

\subsubsection{Planck Dust Map}
When inferring the MW dust from the Planck dust maps instead of SF11, we find that $H_0$ shifts by 0.39 \kmsmpc. In both the SF11 and Planck cases we make a selection of $E(B-V)_{\rm MW} < 0.25$ mag. 

\subsubsection{with-$i$}
We infer the model parameters for SALT2 with the $i$-band included in both the calibrator and the Hubble-flow data. The specific $i$-band filter used for each object is summarized in section~\ref{sec:filter}. We find a shift of 0.03 \kmsmpc. 
\input{tables/analysis_systematics_withtrgbOff}

\subsection{Sample Selection Cases}
\label{ssec:sample_select}
We motivate our fiducial sample selection in section~\ref{sec:sample}. However, there are alternate selection protocols that are relevant to stress test the inferred $H_0$. 
\subsubsection{$x_1$-split}
\label{ssec:x1_split}
We test whether subsamples of SNe yield consistent $H_0$ values. We divide the sample into two bins of  $x_1 >, \leq 0$, i.e. ``high" and ``low"-$x_1$. This splits the calibrators into 11 in the high-$x_1$ bin and 16 in the low-$x_1$ bin. We find a $\Delta H_0$ = 0.65 \kmsmpc. We note that in this case, the $\alpha$, $\beta$ and $\Delta$ are refitted for each subsample, therefore, it is not necessary for the split cases to lie on either side of the fiducial case since their standardization parameters can differ from the fiducial case.
In recent work, it has been noted that the population of SNe~Ia with $x_1 \leq -0.5$ might have a different width-luminosity relation, i.e. $\alpha$ compared to the SNe with $x_1 > -0.5$. We, therefore, also test with the value of the $x_1$ split fixed to -0.5 and find $\Delta H_0 = 1.63$ \kmsmpc. This higher difference is attributed to the six SNe that cross over from the low- to high- $x_1$ bin increasing the uncertainty in the low-$x_1$ bin. In the rest of the analyses, we split the sample at $x_1=0$.

Further, we test how much this difference depends on the assumed lightcurve fitting formalism. For SALT3, the split in $x_1$ is 1.34 \kmsmpc and 2.99 \kmsmpc for Dovekie. More recent SALT models seem to point to a larger difference in $H_0$ split between the low- and high-$x_1$ sample.
We test what is the likelihood that such a split is a random chance event. To do so, we shuffle the labels of $x_1$ randomly and then apply the split and see what fraction of realizations show an effect $\geq$ the observed $|\Delta H_0|$. We find for SALT3 and Dovekie, that for 100 realization the split is $\geq$ only in 23$\%$ of the cases. Thus, the 
$x_1$-split is suggestive but not statistically decisive with a $p$-value of 0.23: it identifies a possible population-matching vulnerability, but the current sample size is insufficient to establish it as a detected population-dependent bias.

\subsubsection{$c$-split}
Similar to the case above for $x_1$ we also test the impact of the split in $c$ on the inferred $H_0$. As with the first test with $x_1$ we split at $c = 0$. We find that the $c$-low and -high cases differ by a $\Delta H_0 = 1.89$ \kmsmpc. To test whether this effect is dominated by the Hubble flow or the calibrators, we perform the same fit with only the calibrators split by $c$ and subsequently only the Hubble flow split by $c$. In both cases we get $\Delta H_0 = 1.4$ \kmsmpc, $\Delta H_0 = 1.3$ \kmsmpc suggesting that no one rung is driving the shift. The shift with SALT3 is 1.16 \kmsmpc and with Dovekie is 1.76 \kmsmpc. 

The low-$c$ sample has $\sigma_{\rm int}$ of 0.082 mag whereas the $\sigma_{\rm int}$ is larger for the high-$c$ sample of 0.15 mag. It is expected that the scatter for redder SNe would be higher. This could be due to diversity in the dust laws within the distribution of SN~Ia host galaxies or intrinsic color differences. We discuss this in section~\ref{sec:discussion}. The small scatter of the blue SNe provides a possible route to reduce the systematic uncertainty in future, larger sample sizes.

We run a similar randomisation for the $c$-split and find a $p$-value of 0.2 hence, we cannot exclude the null hypothesis that this split is a random realization, suggesting we need a larger sample. 


\subsubsection{CCD calibrators only}
Some of the calibrator SNe were observed before it was commonplace to observe SNe on CCDs. Hence, the data is taken with phototubes, which would be more difficult to cross-calibrate with the SNe in the calibrator and Hubble-flow samples observed on CCDs. We test what the impact is on $H_0$ of removing these SNe. There is a total of three objects, SN1980N, SN1981B, SN1981D that are rejected by this cut. A fourth object, SN1989B is already rejected by the SALT parameter cuts. Removing these objects leads to shift in $H_0$ of 0.29 \kmsmpc. 

\subsubsection{1991T-likes}
SNe~Ia have different subtypes based on their spectroscopic and photometric properties. In our initial selection, we removed the 91bg-like, Ia-CSM and Iax subtypes as it is known that they are peculiar and likely originate from a different progenitor population compared to the ``normal" SNe~Ia subtype. 
A more subtle point arises when looking into the SN1991T-like subtype. They are classified based on the appearance of high-ionization Fe lines in their early spectra which are not prominent at maximum light and later phases. 91T-likes are slower declining and brighter than the average SN~Ia. They are preferentially found in young, star-forming environments. 
There is some discussion in the literature about whether 91T-likes can be considered normal SNe~Ia. While they do obey the width-luminosity relation, some of their properties differ from normal SNe~Ia \citep[e.g., see][]{2022ApJ...938...47Phillips,2024ApJS..273...16Phillips}. In previous analyses for inferring $H_0$ \citep[e.g.][amongst others]{2023MNRAS.524..235Dhawan}, 91T-likes were assumed to be similar to the normal population. 
We test the impact of removing 91T-likes from the sample on the inferred value of $H_0$. We take our subclassifications from the literature and find that $H_0$ only shifts by 0.18 \kmsmpc.

\subsubsection{Fit Quality Test (good $x_1$)}
The calibrator sample is more nearby ($D_L \sim 20$\,Mpc or nearer) compared to the Hubble-flow sample ($D_L \sim 100-200$ Mpc for the median redshift). The calibrators also have a denser cadence for the lightcurve sampling and higher signal-to-noise as they are brighter. This reflects in the typical uncertainty for the inferred $x_1$. We truncate the Hubble-flow sample to the maximum uncertainty in $x_1$ in the calibrator sample.  With this new subsample we term ``good fit" we find $H_0$ shifts are consistent at 0.02 \kmsmpc. 

\subsubsection{Parameter Matching Calibrators and Hubble flow}
From Figure~\ref{fig:salt2_wavecov}, we see that the Hubble flow spans a larger range of parameters than the calibrator sample. This is true for both $x_1$ and $c$. We test what impact that has on the inferred $H_0$. Similar to the fit quality test, we truncate the Hubble flow to have only the range of $x_1$ and $c$ in the calibrators. This shift $H_0$ by 0.31 \kmsmpc. 
\subsubsection{$\alpha$ inference}
Recent literature, both for low- and high-$z$ SNe~Ia has shown that $\alpha$ differs between the fast declining population (i.e. low-$x_1$) and the slow declining population (i.e. high-$x_1$). We, therefore, fitted the fiducial case with a broken $\alpha$, i.e. with $\alpha_{\rm low}$ and $\alpha_{\rm high}$ as distinct free parameters. 
However, previously analyses of the local distance ladder have assumed a single $\alpha$. Here we test how much the assumption changes $H_0$ and find a shift of  0.25 \kmsmpc. The $\alpha_{\rm low} = 0.195 \pm 0.021$ and $\alpha_{\rm high} = 0.094 \pm 0.031$, consistent with the differences seen in the literature \citep{2025A&A...695A.140Ginolin,2025A&A...702A.190Dhawan,2025ApJ...986..231Rubin}. 

\subsubsection{Hubble Flow Survey}
Our sample includes three homogeneously observed subsamples of SNe~Ia in the Hubble flow. We check the consistency of $H_0$ inferred from all the surveys. The values differ from the fiducial by 0.44, 1.15 and 1.03 for Foundation, CSP, CfA respectively.  We find that the values between Foundation and CSP (the maximal difference) differ by $\Delta H_0 = 1.58 $ \kmsmpc. We test whether this difference is caused by the quality of fits between the two samples. To have a uniform fit quality cut, we only select the ones that have $\sigma(x_1) < 0.5$ and find that $\Delta H_0 = 1.5 {\rm km s^{-1} Mpc^{-1}}$, suggesting that the existing fiducial selection on fit quality is not the driving force behind the observed differences.


\begin{figure}
    \centering
    \includegraphics[width=.52\textwidth]{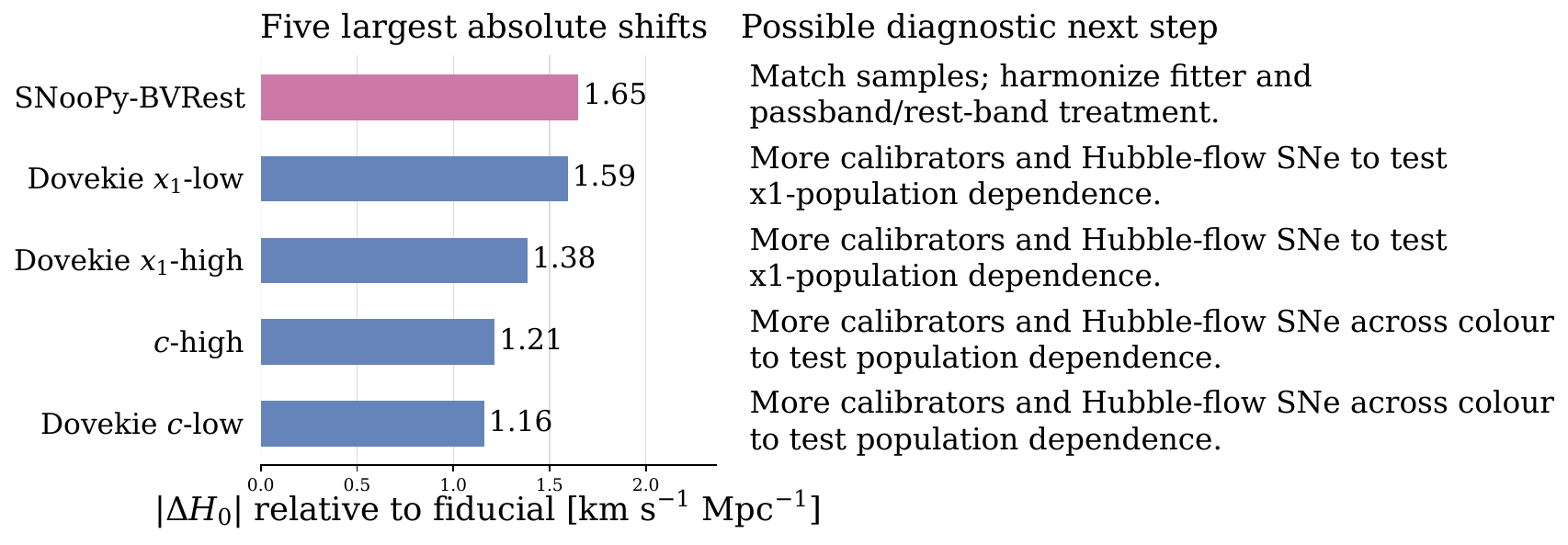}
    \caption{The top five largest shifts out of the set of variants. The histogram color is coded by the category of the variant, as shown in Figure~\ref{fig:h0_sys_summary}. The text refers to the possible way in which the shift can be understood and potentially reduced to achieve a 1$\%$ target accuracy and precision.}
    \label{fig:top5_sys}
\end{figure}
\subsubsection{Selection Effects}
In our study, we have made a maximum redshift cutoff at $z = 0.03$ for CfA, CSP and $z = 0.06$ for Foundation. To test how much this cut impacts the final inference of $H_0$. We perturb this cut coherently by a $\Delta z = 0.005$, i.e. $z_{\rm max} = (0.025, 0.055)$ on the lower end and $z_{\rm max} = (0.035, 0.065)$. These individually shift $H_0$ by 0.11 and 0.27 ${\rm km^{-1} s^{-1} Mpc^{-1}}$. This demonstrates that the upper redshift limit cut does not significantly impact the inferred $H_0$ value. 

We also test the impact on the $H_0$ uncertainty of not making any selection cut - while keeping all the other cuts the same. We find that without any $z_{\rm max}$ cut for any of the surveys, we find a difference of only 0.02 \kmsmpc in $H_0$. 


\subsection{Peculiar Velocity Correction}
\label{ssec:pv_corr}
For our fiducial case we correct the redshifts with the Manticore simulations of the local large scale structure. As described in Section~\ref{ssec:pec_vel}, there are different methods to compute the peculiar velocity correction. If we use the 2M++ set of corrections, $H_0$ shifts by 0.48 \kmsmpc. Not applying any PV correction changes $H_0$ by 0.05 \kmsmpc. We take the spread in the cases to be the uncertainty term in $H_0$ from the PV corrections. 
\input{tables/summary_sys_categories}

\section{Discussion}
\label{sec:discussion}
\input{tables/table_matchedliterature_H0}

We inferred $H_0$ from a complete sample of local SNe~Ia with TRGB distances, calibrating the tracers in the Hubble flow. 
We explored the impact of different analysis assumptions and sample selections on the inferred value of $H_0$. The analysis assumptions are changed at the level of inferring properties of the lightcurve parameters from the photometry, whereas the sample selection cases are applied after the lightcurve fits in the process of inferring $H_0$. We simultaneously infer the SN~Ia nuisance parameters along with the cosmology, when the lightcurve model is defined so, i.e. for SALT and SNooPy. For the first time, to our knowledge, we fit a large sample of SNe~Ia consistently with different lightcurve fitting tools to infer $H_0$ to also analyse the impact of the lightcurve fitting approach on the final inferred $H_0$.  
\begin{figure}
    \centering
    \includegraphics[width=0.5\textwidth]{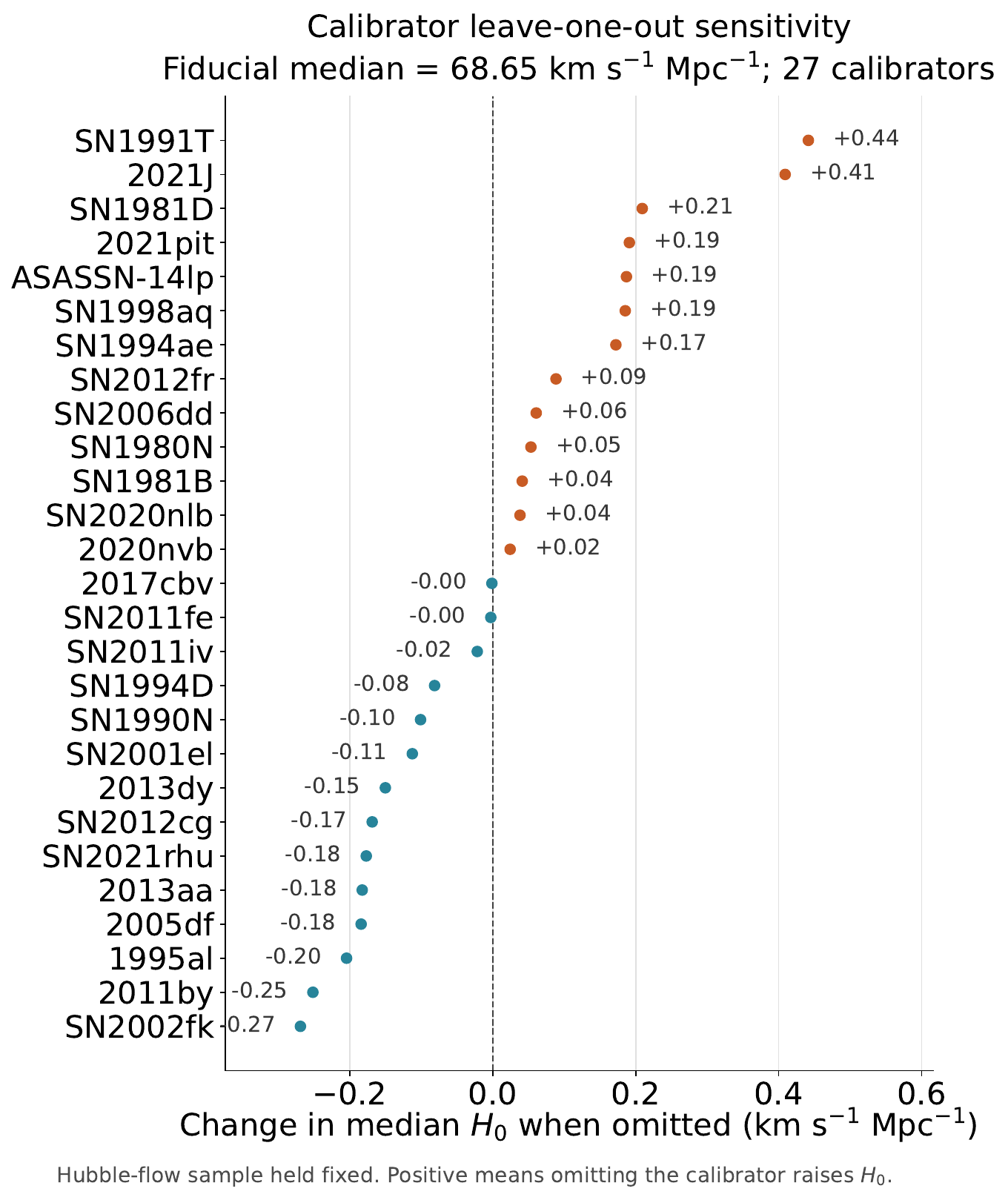}
    \caption{The shift in $H_0$ relative to the fiducial case with each individual calibrator dropped out. The range of shifts is $\sim -0.2 - 0.4$ \kmsmpc.}
    \label{fig:h0_loo}
\end{figure}
We compress the information in the alternate case shifts into a systematic uncertainty. We do so by splitting the systematic uncertainty term by category into four sources: model framework (RMS$_{\rm model}$), analysis choice (RMS$_{\rm analysis}$), sample choice (RMS$_{\rm sample}$), and peculiar velocity (RMS$_{\rm PV}$), where ${\rm RMS}_X = \sqrt{\frac{\sum_i \Delta^2}{N}}$, where $N$ is the number of variations in the group. The total systematic uncertainty term is,
\begin{equation}
    \sigma_{\rm sys}^2 = {\rm RMS}_{\rm model}^2 + {\rm RMS}_{\rm analysis}^2 + {\rm RMS}_{\rm sample}^2 + {\rm RMS}_{\rm PV}^2 
\label{eq:sigma_sys}
\end{equation}
wherein each individual term is the RMS of all the alternate cases tested in that category (see Table~\ref{tab:sys_summary} for the values in each category). We specifically chose the RMS as it accounts for any coherent shifts along with the spread in a given category. 
The fitting refers to the model used for obtaining the lightcurve parameters, and it includes five choices, i.e. SALT2, SALT3, Dovekie, SNooPy and BayeSN. For the analysis choice, we include the different filter combinations, Milky Way Dust distributions and dust laws. Finally for the sample choice, we include all the cases in section~\ref{sec:infer_h0}. For each variant we subtract the fiducial posterior median from the variant
   posterior median to obtain $\Delta_i$. Within each of the four groups we compute  the RMS with equal weight per included row. We adopt
   the quadrature sum of each of these four RMS values as the SN systematic allowance, which is 1.21 \kmsmpc. The variants share many of the same SNe, and changing the sample also introduces finite-sample fluctuations.
   Adding the four terms in quadrature is our convention for summarizing sensitivity to
   these choices. We have not calibrated a 68\% coverage probability for this allowance. The implications of using alternate statistics is presented in Section~\ref{sec:sensitivity_compression}. In summary, we find that the unweighted RMS is neither the largest or the smallest sensitivity allowance from the variants tried, hence, we proceed with this statistic as the systematics allowance.

We find that changing the underlying SALT model shifts $H_0$ by $\sim 0.1-0.4$ \kmsmpc. 

Subdividing the sample by $c$,  the redder and bluer halves shift $H_0$ by -1.21 and 0.68 \kmsmpc relative to the fiducial fit, giving a separation of 1.89 \kmsmpc. While the uncertainties naturally increase due to the decrease in sample size for each subsample, the shift in the central value is comparable to or larger than the size of the current statistical uncertainty from our sample. As we aim to have 1$\%$ measurement of $H_0$ from the SN~Ia distance ladder in the future, these effects, which themselves are $\sim 2\%$ shifts will be important to understand in more detail. 

\subsection{Sample Selection}
\label{ssec:sample_select_discuss}
While our nominal strategy includes 35 variants (including the fiducial case) that comprise the final systematic error budget, we also test other sample selections as a sensitivity check. The direction of $H_0$ shifts was only seen after unblinding. All tests considered here shift $H_0$ by less than the statistical uncertainty, and all but one of the tests have smaller shifts that half the statistical uncertainty. We start by removing the four galaxies that host more than one SN: NGC1316, NGC1448, NGC1404, and NGC5643. These host a total of eight SNe as yet unremoved (SN2007on having already been removed due to a poor fit): SN1980N, SN1981D, SN2001el, SN2006dd, SN2011iv, SN2013aa, SN2017cbv, and SN2021pit . With these 19 hosts, we infer $H_0=68.84 \pm 1.1$ \kmsmpc, a shift of only 0.19 \kmsmpc. 
Furthermore, if we remove the objects from the new HST GO-17079 program, we find a shift of 0.65 \kmsmpc. We also test the sensitivity of our results to the choice of data source for calibrators with multiple data sources. This includes six SNe: SN2011fe, SN2012cg, SN2012fr, SN2013aa, SN2013dy and SN2017cbv. Removing these SNe changes $H_0$ by $-0.56$ \kmsmpc, with a slight increase in statistical uncertainty to 1.14 \kmsmpc.  If we do not apply Chauvenet's criterion, we find $H_0=68.82 \pm 1.16$ \kmsmpc; the increase in the uncertainty is due to the increase in the intrinsic scatter. Without including the host mass step, we infer $H_0 =68.73 \pm 1.04$ \kmsmpc, a small shift of only 0.08 \kmsmpc, but with an increase in the intrinsic scatter to 0.122 mag. In our sample, 13 calibrators which were observed in the standard filters to be on the Vega reference system. Adopting instead the zeropoints from \citet{2005PASP..117..810S}, lowers $H_0$ by $0.76$ \kmsmpc (see Section~\ref{sec:filter} for details on the calibrators). 
We also test the impact of including early-time  ($t < -10\,\mathrm{d}$) data. This shifts $H_0$ by only +0.23 \kmsmpc. Nevertheless, we retain the fiducial cut (i.e. data starting from $t \geq -10\,\mathrm{d}$) as the SALT2 model is known to perform poorly at earlier phases \citep{2025A&A...694A...2R}. 
None of the sample selection choices impact $H_0$ by more than one standard error.  We also show that there is no singular calibrator that pulls the $H_0$ by more than $\sim 0.4$ \kmsmpc in either direction (see Figure~\ref{fig:h0_loo}).
\begin{figure}
    \centering
    \includegraphics[width=0.48\textwidth]{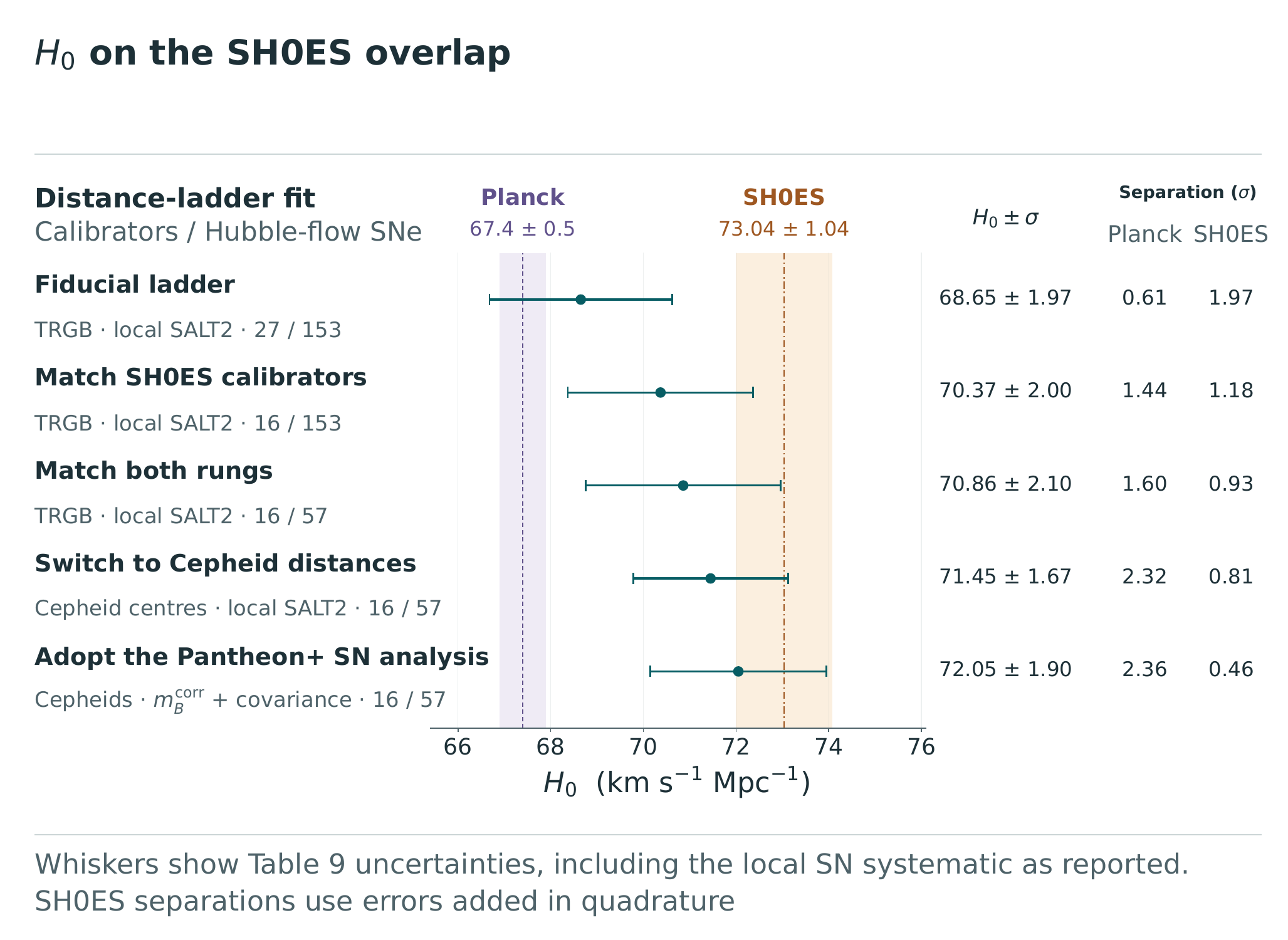}
    \caption{Comparison of the $H_0$ value inferred from the overlapping sample with SH0eS (calibrator and then both calibrator and Hubble flow). Subsequent points show the change in $H_0$ by changing the distance indicator and the SN~Ia methodology. }
    \label{fig:h0_comp_whiskers}
\end{figure}
\subsection{Comparison to literature samples}
There is no independent reason to reduce our sample, so the tests in section~\ref{ssec:sample_select_discuss} are sensitivity checks and not additions to the systematic error budget. 
Restricting our sample to exactly match the calibrator and Hubble-flow samples used by SH0ES in their analysis of the Pantheon+ SN~Ia compilation \citep{Riess2022,Brout2022_PantheonPlus}. 
This significantly reduces the sample to 16 calibrators and $H_0 = 70.37 \pm 2.0$ \kmsmpc. When also matching the Hubble flow, we have  57 SNe and results in $H_0 = 70.86 \pm 2.1$ \kmsmpc, a shift of 2.21 \kmsmpc relative to our fiducial result. Within the SH0ES overlap, the TRGB-calibrated values remain within 1.6 $\sigma$ of Planck, and swapping to Cepheid distances for the same 16 calibrators changes $H_0$ by only 0.6 \kmsmpc. Most of the shift therefore comes from which SNe are included, not from the distance indicator.  Replacing our SALT2 fits with the Pantheon+ fit values, while retaining our analysis pipeline, lowers $H_0$ by 0.74 \kmsmpc. If we use the standardized magnitudes and covariances and from Pantheon+, the value of $H_0$ increases by 0.6 \kmsmpc. We also consider a more relaxed cut, including all SNe~Ia common to our sample and Pantheon+, comprising 20 calibrators and 147 Hubble-flow SNe. For this subsample, $H_0$ is 70.07 \kmsmpc, which is lower by 1.07 \kmsmpc when using the Pantheon+ fits and higher by 0.97 \kmsmpc when using the Pantheon+ standardized magnitudes and covariance matrix. These tests indicate that differences in the SN~Ia analysis can change $H_0$ by $\sim 0.35 -1$ \kmsmpc, i.e. at most comparable to our statistical uncertainty. 
For the SH0ES objects not in our sample (25 calibrators, 181 Hubble-flow SNe) we obtain $H_0= 74.33 \pm 1.23$ \kmsmpc from the released data products. No TRGB distances are available for these hosts, so we cannot separate the effect of the calibrator sample from that of the distance method or the SN analysis. We therefore do not combine the two subsets. An inverse-variance average would be dominated by the subset with the lowest uncertainty quoted, and our results indicate that SN-side systematics of the size found here ($\sim 1.2$\kmsmpc) are not negligible for any single calibrator sample. As an illustration only, a simple combination gives $72.59 \pm 2.7$ \kmsmpc, which is within 1.9 $\sigma$ of Planck and 0.2 $\sigma$ of SH0ES, showing how weakly either value is constrained by the present subsets. The TRGB distances used here are homogeneous and were measured blind. Whether the more distant SH0ES-only sample is representative cannot be established with the current data, and the same caveat applies to ours. Resolving this requires larger calibrator samples with distances from more than one indicator for the same hosts.
 A summary of the numbers is provided in Table~\ref{tab:h0-shoes-overlap}. 

We also compare our result with that of \citet{Freedman2019}. Of the 17 overlapping SNe~Ia, 13 pass our cuts. Using this subsample and the distances from \citet{Freedman2019}, we obtain $H_0= 69.4 \pm 1.4$ \kmsmpc. Relaxing our cuts allows us to include four additional SNe (SN1989B, SN1998bu, SN2007on, SN2007sr), and we find $H_0 = 69.63 \pm 1.2$ \kmsmpc. We also refit SN2007af using the pipeline described above and the distance from \citet{Freedman2019}, resulting in $H_0 = 70.02 \pm 1.2$ \kmsmpc, in good agreement with the result reported in their paper. These comparisons further highlight the sensitivity of $H_0$ to sample selection.

\subsection{Robustness of the systematic error}
We find a systematic uncertainty on $H_0$ of 1.21 \kmsmpc. The question we address here is how this number changes based on removing individual sources of systematic uncertainty, and hence, if those terms were minimized - e.g. by understanding the underlying effect and applying a motivated correction or using data where the effect is lower. This would tell us what would the remaining uncertainty be in future work.  
We do this by testing different methods for computing each individual $\sigma$ as well as removing sets of individual alternate cases and recomputing the errors.  We start by removing the $x_1$ split case and find that $\sigma(H_0) = 1.15\, {\rm km s^{-1} Mpc^{-1}}$ and when removing the $c$-split $\sigma(H_0) =1.14\, {\rm km s^{-1} Mpc^{-1}}$.  Without the SALT3 alternate cases, $\sigma(H_0) = 1.26\, {\rm km s^{-1} Mpc^{-1}}$, without the Dovekie case it is 1.28 \kmsmpc , and without the MWDust-Planck case $\sigma(H_0) = 1.21\, {\rm km s^{-1} Mpc^{-1}}$. If we don't consider the variants with the individual subsamples in the Hubble-flow survey, then the error is 1.26 \kmsmpc. Our set of variants was predetermined based on a reasonable set of alternate analysis assumptions - and not to make the error term smaller or larger. This is demonstrated above as dropping some variants increases the uncertainty while dropping others lowers it. 
From our finding, no single alternate case is driving the systematic error. 

Within some alternate analyses there is not a one-to-one match in the sample used to estimate the uncertainty. Therefore, we test what the systematic uncertainty produced by sample matching all individual cases to the fiducial sample is. This only impacts a few variants, e.g. it will not impact variants where the sample is changed by design. The cases we rerun with the sample match is SALT3, Dovekie, Snoopy, BayeSN, with-$i$ and Planck MW dust. When replacing the native samples with matched sample fits, we find an almost identical error budget of 1.21 \kmsmpc.

The method for quantifying the systematic error involves grouping the variants into approximately separable classes and computing the RMS within each group. This is not a unique statistic to quantify the robust allowance of the systematic errors. There are several compression statistics, summarized in Appendix~\ref{sec:sensitivity_compression}. In Appendix~\ref{sec:sensitivity_compression}, we discuss why extreme cases like picking the global median or the maximum (either global or in groups) would not be justified. From the various compressed statistics, we conclude that our choice of the unweighted RMS is not overly conservative. The category RMS gives equal weight to each variant within its group and retains shifts shared by several variants. We quote the combined value as an empirical allowance for the choices tested. 

A population-aware excess-split metric would suggest that the systematic error term could be higher at 1.33 \kmsmpc, as it weighs the $x_1/c$ splits higher. A simple median absolute shift would not be a viable representation of the level of allowance of variation for $H_0$. This is because, adding variants with small shifts can artificially downweight the larger shifts, converging to 0. Our fiducial case protects against an artificial downweighting since the addition of cases to one grouping would not impact the systematic in the others. 
\subsection{Understanding the origin of the shifts}
The sensitivity variants span a range of well-motivated groups. The scale of the $H_0$ shift is also seen to be varied. The biggest effects and possible ways of overcoming them are presented in Figure~\ref{fig:top5_sys}. We discuss the possibilities for what could be the origin of the observed shifts. In this discussion we start with the largest shifts in $H_0$.  
We find, interestingly, that the inferred $H_0$ from the low- and high-$c$ cases are shifted from each other by 1.89 ${\rm km s^{-1} Mpc^{-1}}$. Due to the small statistics of the subsamples, the split is not a definite detection of population-dependent bias. It rather identifies population standardization as one of the largest sensitivity directions in the current distance ladder.  The large scatter in the high-$c$ subsample is suggesting that the SALT2 dust law might be an incomplete description of the SN~Ia color. This could be, in part, due to the diversity of the dust law in SN~Ia host galaxies that the current standardization procedure does not account for \citep{2014ApJ...789...32Burns,2015MNRAS.453.3300Amanullah}. The other possibility is intrinsic differences between the color distribution of the populations that could arise due to differences in the progenitor population. These have been traced using the correlation between Hubble residuals and underlying local host galaxy properties, e.g. specific star formation rate (sSFR) as argued in \citet{Rigault2020}, though the analyses in \citet{Jones2015,Jones2018} suggest this might not impact $H_0$ beyond the 1$\%$ level. 
The trend of differing $H_0$ based on the $x_1$ of the SN was also observed with the Pantheon+ SNe~Ia, i.e. with the calibration of the SN~Ia luminosity using Cepheid variables, in \citet{Martins2025}. A more detailed analysis of the correlation between the Hubble residuals and local host properties will be done in future work. There are only 16 SNe in the calibrator sample which have ($x_1 < 0$), and therefore, 11 SNe with $x_1 \geq 0$. Since these are small statistics, building the calibrator sample is very important to understand the cause of the difference in $H_0$. 

In our analysis, we have used the \texttt{SNooPy} inference pipeline with restframe filters fixed for all surveys to the standard $B$ and $V$ independent of the actual observer frame filter. We also tested the alternate scenarios of not fixing the restband and fixing the Foundation objects to $B$ and $r$ restbands This leads to differences of order $\sim 0.8 - 1.5$ \kmsmpc. We note that these alternate scenarios are not a priori justified, unlike the BVRest scenario - as a measurement of $H_0$ requires the same restframe waveband comparison across rungs and surveys. The above test was only to get a sense of the differences between \texttt{SNooPy} and SALT for the various approaches. Such differences are similar in magnitude to the differences in $H_0$ from the distance ladder in different filters  \citep{Burns2018}.

We also found a difference between inferred $H_0$  when we restrict the Hubble-flow sample to only have Foundation or CSP SNe. Such a shift between Foundation and other SN samples has also been seen in dark energy inference \citep{Jones2019}. One possible reason could be the difference in host galaxy demographics between the different low-$z$ samples, e.g. the specific star formation rates (sSFR), as shown in \citet{Jones2019}. 
The CSP-I sample targeted larger host galaxies \citep[e.g.,][]{Burns2018}. More detailed survey simulations are needed to understand the cause of the shift. For the purposes of this paper, it is of interest that the size of this shift is of order or larger than the fiducial statistical error.  This difference highlights the need for a future more volume-complete sample. 
We note that the shift between BayeSN and SALT is comparable to what is found in \citet{Casertano2026}. However, comparably we find a larger shift between SALT2 and \texttt{SNooPy}, even for the matched sample. Possible causes of this difference can be the generation of template used (even if in the same version of the software), the surveys used in the Hubble-flow and the filter combination fitted.   
\subsection{Impact of $q_0$, $j_0$}
Recent results from \citet{2026arXiv260605358T} suggested that the assumption on dark energy properties, as made in Section~\ref{sec:infer_h0} can impact local $H_0$. We infer $H_0$ by fixing $q_0$, $j_0$ to the values from the best fit DESI BAO, DES SN~Ia and the CMB \citep{DESI_DR2_2025}, i.e. $q_0 = -0.283$, $j_0=-0.45$. We find this only lowers $H_0$ by 0.3 \kmsmpc to 68.35 \kmsmpc. Our selection choices, i.e. with a redshift cut such that all of our sample is $<0.06$ makes us less sensitive to the assumption of $q_0$ and $j_0$.
\subsection{Outlook for future work}
From our investigations with sample selection, we found that there are differences of order $\sim 1 - 2$ \kmsmpc when applying different analysis assumptions and dividing the sample based on the $x_1$ and $c$ values. However, as the calibrator sample gets divided, the uncertainty increases from the fiducial 0.98 \kmsmpc to $\sim 1.5 - 1.9$ \kmsmpc. We, therefore, require that there is a large sample of local SNe~Ia - with a well characterized selection function and high-cadence SN~Ia data. The primary distances can be obtained to farther distances with JWST NIRCam, compared to HST ACS \citep{Dhawan2022,2024ApJ...966...89Anand}. NIRCam can feasibly probe out to distances of $\sim 40$\,Mpc. 
Such a well-characterized sample is available due to the wide-field rolling SN~Ia survey from the Zwicky Transient Facility \citep{Graham2019,Bellm2019}. Crucially, ZTF also has a large spectroscopically classified Hubble-flow sample of $\sim 2600$ SNe~Ia \citep{2025A&A...694A...1R} after quality cuts. This will allow us to minimize photometric calibration systematics by having both the calibrator and Hubble-flow SNe observed with the same instrument. Moreover, with a larger calibrator sample, we could be able to test the impact of selection with better statistical precision. 
As we have found that the contribution to the uncertainty from the different fitters is 0.8 \kmsmpc, a potential future test would be to retrain the fitters with the same input data to evaluate how much the training data and empirical template assumptions affects this difference. A summary of the top systematic effects and potential routes to overcome them is shown in Figure~\ref{fig:top5_sys}.
\section{Conclusions}
\label{sec:conclusion}
We have performed a blinded analysis to infer the Hubble constant from the local SN~Ia distance ladder, calibrated to the TRGB method. We quantified the systematic uncertainty in the distance ladder via an empirical sensitivity approach.

We find $H_0$ = 68.65 $\pm$ 0.98 (stat) $\pm$ 1.21 (sys, SN) $\pm$ 1.2 (sys, TRGB) \kmsmpc, within 1$\sigma$ of Planck+$\Lambda$CDM. The SN systematic is set mainly by the lightcurve fitter and sample definition. Our main findings are as follows.

\begin{itemize}
    \item The largest deviation in the inferred $H_0$ is between the low and high-$c$ subsamples, a $\Delta H_0$ of 1.89 \kmsmpc and 2.99 \kmsmpc for SALT2 and Dovekie respectively. Similarly large deviations are seen for $x_1$ split when using the SALT3 and Dovekie models. Possible explanations include dependencies on local environmental properties or variations in the dust extinction law, neither of which we explicitly account for in this study. 
    \item We find a difference in the inferred $H_0$ depending on the Hubble-flow survey, with the CSP and Foundation surveys differing by 1.5 \kmsmpc.
    \item The spread in $H_0$ due to the fitting algorithm used is 0.8 \kmsmpc. This includes three variations of the SALT model, SNooPy and BayeSN. Reducing this source of uncertainty is crucial to achieving 1$\%$ precision in $H_0$. 
    \item Switching from SALT2 to SALT3 shifts $H_0$ by 0.43 \kmsmpc in the native samples. This comparison measures the combined effect of the model change and sample membership. While this is not the dominant effect in our systematic uncertainty budget, it presents a challenge to the eventual goal of achieving 1$\%$ precision on $H_0$. 
    \item From our different analysis variants, we find that using the local color instead of global mass leads to a shift of 0.35 \kmsmpc. A similar shift of 0.39 \kmsmpc is seen when replacing the SF11 Milky Way dust map with the \emph{Planck} dust map. 
    \item Comparing the inferred $H_0$ across different peculiar velocity models, we find an uncertainty contribution of 0.3 \kmsmpc. 

\end{itemize}

We find consistency between our estimate of $H_0$ and the standard-model prediction from \emph{Planck} \citep{Planck2018}. Other measurements have reported a significant tension, and in the previous section we explored possible origins of this discrepancy, which we summarise here.  The largest shift arises from restricting the sample to the exact overlap with the SH0ES SN, resulting in 1.72 and 2.21 \kmsmpc depending on whether the calibrators or both rungs are considered, respectively. Due to the small overlapping calibrator sample (16 SNe in 14 hosts), we cannot conclude whether this is a systematic effect or a statistical fluke. Increasing this sample is, therefore, critical. Swapping out the TRGB distances for those from Cepheids further shifts $H_0$ by $\sim 0.6-0.7$, while differences in the SN~Ia analysis methodology can contribute $\sim 0.4 - 0.8$\,\kmsmpc. While we do not definitively claim this is the origin of the difference, in principle, an additive combination of these effects can explain most of the difference between our value and a higher $H_0$ obtained in the literature.

We find population splits by width and color give some of the largest shifts, but they are not yet statistically significant with the present calibrator sample. We emphasize that the limitations that we have identified are not specific to this analysis. Any SN Ia determination of the local H$_0$, regardless of the primary calibrator or lightcurve model adopted, is limited by the small number of calibrators and by how well they represent the Hubble-flow population. The larger total uncertainties found here can apply broadly. Reaching a robust uncertainty of 1\% on the local value of $H_0$ will therefore require a community-wide effort: a substantially larger calibrator sample, matched photometric systems, and a Hubble-flow sample with a known selection function. These goals are well suited to ZTF combined with JWST TRGB distances \citep[e.g.][]{Dhawan2022}.

\section*{Acknowledgements}
We thank Stephen Thorp, Mathew Smith and Chris Burns for helpful discussions. Particular thanks to Taylor Hoyt for his independent analysis of the TRGB, and thanks to Kayla Owens and Richard Smith for their contributions to the CCHP. 
S.D. and A.T. are supported by UK Research and Innovation (UKRI) under the UK government’s Horizon Europe funding Guarantee EP/Z000475/1. 
T.E.M.B. is funded by Horizon Europe ERC grant no. 101125877.
L.G. acknowledges financial support from MCIN and AEI 10.13039/501100011033 under projects PID2023-151307NB-I00, CEX2020-001058-M, and by the MaX-CSIC Excellence Award MaX4-SOMMA-ICE.  
A.G.\ acknowledges financial support from {\em Vetenskapsr\aa det}, the Swedish Research Council through grants projects Dnr 2025-03692; and the Swedish National Space Agency, Dnr 2023-00226. 
M.G. is supported by the European Union’s Horizon 2020 research and innovation programme under ERC Grant Agreement No. 101002652. S.D. acknowledges his dog Thundercat who passed away during the time this analysis was conducted.

\bibliography{sample701}{}
\bibliographystyle{aasjournalv7}
\appendix 
\input{tables/filters_final}

\section{Data Sources and Filter Functions for fitting}
\label{sec:filter}
The process of inferring the SN~Ia properties is described in section~\ref{sec:methodology}. For each of the fitter, we need to know the filter functions for the wavebands in which the observations are taken. We summarise the filter functions and the zeropoints for the photometry in Table~\ref{tab:lightcurve_filters}. We provide the reference for the sources of the photometry for each of the calibrators and the Hubble-flow surveys, divided into groups with common sets of filters, e.g. CfA3 4Shooter and keplercam and reported separately. Dovekie filters for those that are different from previous literature are taken from \citet{Popovic2025}. 
For SN~2011fe, we used data from \citet{Richmond2012} due to larger post-peak coverage. However, if we swap the data for the LOSS lightcurve from \citet{Stahl2019LOSS} we find $H_0$ increases by 0.16 \kmsmpc. Similarly, for SN2012cg, we used data from \citet{Marion2016} since it was observed on the same system as the CfA Hubble-flow sample. We tested replacing the \citet{Marion2016} lightcurve with \citet{Stahl2019LOSS} data and it reduces $H_0$ by 0.3 \kmsmpc. Replacing the \citet{Riess1999} photometry of SN~1994ae with \citet{Riess2005} only increases $H_0$ by 0.24 \kmsmpc. As mentioned in Table~\ref{tab:lightcurve_filters}, correcting the standard filter zero points to the values from \citet{2005PASP..117..810S}, moves $H_0$ lower by 0.76 \kmsmpc. These tests were carried out after unblinding and do not feature in the central value or the uncertainty reported but are presented as independent sensitivity checks. Most shifts are a small fraction of the statistical error budget and all are within one statistical error bar. 

\section{Sensitivity of the SN systematic budget to the compression statistic}
\label{sec:sensitivity_compression}
Our systematic error budget is defined by the quadrature sum of the rms variation in four approximately differentiated groups. There is a potential to use a different compression statistic to quantify the scale of empirical sensitivity. 

For the sample selection group of variants, we performed further sensitivity tests in the section~\ref{ssec:sample_select}. 

We could use an alternate statistic for taken the $\Delta_{\rm excess}$, the excess split amplitude relative to the random-split distribution. This statistic is particularly useful for population level diagnostics, e.g. the $x_1$/$c$ split. Therefore, the term $\sigma_{\rm samp}$ would include the $x_1/c$ split ($\sigma_{\rm pop}$) and the other selection cases ($\sigma_{\rm select}$) . Here 
\begin{equation}
\Delta_{\rm excess} = \sqrt{{\rm max}(0, \Delta_{\rm obs}^2 - {\rm median}(\Delta_{\rm rand}^2) )}
\end{equation}
where $\Delta_{\rm obs} = H_{\rm 0, low} - H_{\rm 0, high}$ and $\Delta_{\rm rand}$ are the random reshuffles described in section~\ref{ssec:x1_split}. Then $\sigma_{\rm pop} = \frac{\Delta_{\rm excess}}{2}$ as an alternate method to quantify the systematic error. From this method, we find a  $\sigma_{\rm pop-aware} = 1.33$\kmsmpc, larger than the fiducial case. 
The quoted SN systematic is not the largest value one could obtain from the tested variants, nor is it the smallest statistically admissible value. It is the category-RMS response of the blinded pipeline to pre-specified analysis and sample perturbations. The  error-weighted rms summary and population-aware split metrics give higher values (summarised in Table~\ref{tab:compress_sys}). The global max is just the highest shift whereas the category max is the quadrature sum of the highest shift in each systematics grouping. 

Therefore, the fiducial case in bold is a baseline robustness allowance rather than as a formally calibrated or maximally conservative bound. 
\input{tables/systematic_compress_stat}

\end{document}

%% file: tables/pec_sne_hf.tex
\begin{table}
\centering
\caption{Subtype/classification tags for excluded supernovae from the Hubble flow sample. The exclusion sample is categorised by the subsample that the SNe belong to. }
\label{tab:sn_exclusion_classes}
\begin{tabular}{|l|l|}
\hline
SN & Classification tag \\
\hline
{\bf CSP} & \\
SN 2002ic & Ia-CSM \\
SN 2004gu & Ia-pec \\
SN 2005bl & Ia-91bg \\
SN 2005ke & Ia-91bg \\
SN 2006mr & Ia-91bg \\
SN 2007N  & Ia-91bg \\
SN 2007ax & Ia-91bg \\
SN 2008J  & Ia-CSM  \\
SN 2008ae & Iax \\
SN 2008bd & Ia-91bg \\
SN 2008bt & Ia-91bg \\
SN 2008ha & Iax \\
SN 2009F  & Ia-91bg \\
SN 2010ae & Iax \\
SN 2009J  & Iax \\
SN 2006ot & Ia-pec \\
SN 2006bt & Ia-pec / 06bt-like \\
SN 2009dc & Ia-SuperChandra \\
SN 2007if & Ia-SuperChandra \\

\hline
{\bf Foundation} & \\
ASASSN-15ga & Ia-91bg-like \\
SN 2017lc & Ia-pec \\
SN 2017mu & Ia-06gz-like \\
ASASSN-15hy & Ia-06gz-like / 03fg-like \\
MASTEROTJ2222 & Ia-91bg-like \\
PS15zn & Ic \\
PS16amf & 2006gz-like \\
PSNJ1300323 & 2006gz-like \\
PSN J2310 & Ia-06gz-like \\
PSN J1628 & Ia-91bg-like \\
\hline
{\bf CfA} & \\
SN 2002es & Ia-02es-like \\
SN 2008A  & Iax \\
\hline
\end{tabular}
\end{table}

%% file: tables/salt_params_calib_hubflow.tex
\begin{table*}
    \centering
        \caption{Fitted parameters for all SNe in the calibrator and Hubble flow sample using the \texttt{SALT2} model. The external information, i.e. host distance for the calibrators and redshift for the Hubble flow SNe are also provided. The parameters are for the fiducial assumptions in the fitting process, see text for details. The uncertainties are 1-$\sigma$ for the parameters, useful for plotting however for fitting the population level parameters we provide covariances  in the github repo associated with the paper. Furthermore, we caution against comparing individual $m_B$ fits with fits from other software, particularly due to a gray, zeropoint convention. This does not impact downstream results, only the scale of $m_B$ for each individual SN. The host distance uncertainty is scaled by $\sqrt{N_{\rm sibling}}$ for galaxies with more than one SN. Complete table provided online.}
    \begin{tabular}{@{}lrrrrrr@{}}
\toprule
SN & Host $\mu$ (mag) / $z_{\rm HD}$ & $m_B$ (mag) & $x_1$ & $c$ & $\chi^2$ & $N_{\rm dof}$ \\
\midrule
\multicolumn{7}{@{}l}{\textit{Calibrator}} \\
SN1980N & $31.466 \pm 0.128$ & $12.437 \pm 0.032$ & $-1.256 \pm 0.127$ & $-0.009 \pm 0.031$ & 21.91 & 23 \\
SN1981B & $31.030 \pm 0.040$ & $11.967 \pm 0.036$ & $-0.826 \pm 0.107$ & $-0.007 \pm 0.042$ & 65.03 & 47 \\
SN1981D & $31.466 \pm 0.128$ & $12.588 \pm 0.059$ & $-1.464 \pm 0.381$ & $0.142 \pm 0.060$ & 8.52 & 14 \\
SN1990N & $31.755 \pm 0.049$ & $12.688 \pm 0.031$ & $0.393 \pm 0.084$ & $-0.010 \pm 0.027$ & 37.66 & 39 \\
SN1991T & $30.812 \pm 0.068$ & $11.566 \pm 0.034$ & $0.683 \pm 0.109$ & $0.110 \pm 0.028$ & 52.38 & 60 \\
\addlinespace[6pt]
\multicolumn{7}{@{}l}{\textit{Hubble flow}} \\
2001V & 0.015557 & $14.632 \pm 0.036$ & $0.906 \pm 0.127$ & $0.014 \pm 0.043$ & 33.02 & 34 \\
2002de & 0.024631 & $16.726 \pm 0.035$ & $0.650 \pm 0.382$ & $0.149 \pm 0.045$ & 5.61 & 7 \\
2002he & 0.024984 & $16.343 \pm 0.051$ & $-1.513 \pm 0.216$ & $0.012 \pm 0.051$ & 13.89 & 13 \\
2003ch & 0.029505 & $16.772 \pm 0.042$ & $-1.071 \pm 0.255$ & $-0.017 \pm 0.053$ & 6.07 & 6 \\
2003it & 0.024267 & $16.443 \pm 0.037$ & $-1.496 \pm 0.175$ & $0.095 \pm 0.049$ & 2.17 & 4 \\
\bottomrule
\end{tabular}

    \label{tab:salt_sample_fits}
\end{table*}

%% file: tables/snoopy_params_tabs.tex
\begin{table*}
    \centering
        \caption{Fitted parameters for all SNe in the calibrator and Hubble flow sample using the \texttt{SNooPy} model. The external information, i.e. host distance for the calibrators and redshift for the Hubble flow SNe are also provided. 
         The uncertainties are the 1-$\sigma$ standard deviation, useful for plotting, however, the covariances are provided in the github repo associated with the paper and should be used for the fitting. The host distance uncertainty is scaled by $\sqrt{N_{\rm sibling}}$ for galaxies with more than one SN. Complete table is provided online.}
\begin{tabular}{@{}lrrrrrr@{}}
\toprule
SN & Host $\mu$ (mag) / $z_{\rm HD}$ & $s_{BV}$ & $B-V$ (mag) & $m_B$ (mag) & $\chi^2$ & $N_{\rm dof}$ \\
\midrule
\multicolumn{7}{@{}l}{\textit{Calibrator}} \\
SN1981B & $31.030 \pm 0.040$ & $0.919 \pm 0.012$ & $0.077 \pm 0.014$ & $11.982 \pm 0.014$ & 77.83 & 77 \\
SN1981D & $31.466 \pm 0.128$ & $0.826 \pm 0.036$ & $0.186 \pm 0.042$ & $12.581 \pm 0.045$ & 11.21 & 14 \\
SN1990N & $31.755 \pm 0.049$ & $1.186 \pm 0.011$ & $0.053 \pm 0.010$ & $12.753 \pm 0.007$ & 35.62 & 44 \\
SN1994ae & $32.210 \pm 0.050$ & $1.038 \pm 0.008$ & $0.062 \pm 0.009$ & $13.138 \pm 0.008$ & 68.82 & 73 \\
SN1994D & $30.972 \pm 0.044$ & $0.804 \pm 0.005$ & $-0.010 \pm 0.010$ & $11.850 \pm 0.009$ & 144.83 & 159 \\
\addlinespace[6pt]
\multicolumn{7}{@{}l}{\textit{Hubble flow}} \\
2001cp & 0.021950 & $0.896 \pm 9.403$ & $-0.206 \pm 0.619$ & $15.373 \pm 9.907$ & 2.79 & 2 \\
2001G & 0.017394 & $1.005 \pm 0.012$ & $-0.090 \pm 0.024$ & $14.885 \pm 0.024$ & 4.06 & 10 \\
2002de & 0.024631 & $1.004 \pm 0.023$ & $0.161 \pm 0.010$ & $16.671 \pm 0.010$ & 12.67 & 12 \\
2002he & 0.024984 & $0.818 \pm 0.011$ & $0.049 \pm 0.018$ & $16.290 \pm 0.020$ & 27.27 & 26 \\
2003ch & 0.029505 & $0.859 \pm 0.024$ & $0.023 \pm 0.036$ & $16.705 \pm 0.034$ & 10.99 & 12 \\
\bottomrule
\end{tabular}
    \label{tab:snoopy_sample_fits}
\end{table*}

%% file: tables/bayesn_params_tab.tex
\begin{table*}
    \centering
        \caption{Fitted parameters for all SNe in the calibrator and Hubble flow sample using the \texttt{BayeSN} model. The external information, i.e. host distance for the calibrators and redshift for the Hubble flow SNe are also provided. Complete table is provided online.
        Complete table is provided online. }
    \begin{tabular}{@{}lrrrrr@{}}
\toprule
SN & Host $\mu$ (mag) / $z_{\rm HD}$ & $\theta$ & $A_V$ (mag) & $\mu_{\rm SN}$ (mag)  & $p_{\rm PPC}$ \\
\midrule
\multicolumn{6}{@{}l}{\textit{Calibrator}} \\
SN1980N & $31.466 \pm 0.128$ & $0.524 \pm 0.324$ & $0.225 \pm 0.097$ & $31.345 \pm 0.111$  & 1.000 \\
SN1981D & $31.466 \pm 0.128$ & $0.836 \pm 0.508$ & $0.512 \pm 0.176$ & $31.017 \pm 0.201$ & 0.872 \\
SN1990N & $31.755 \pm 0.049$ & $-0.657 \pm 0.228$ & $0.234 \pm 0.085$ & $31.748 \pm 0.078$  & 0.988 \\
SN1991T & $30.812 \pm 0.068$ & $-0.718 \pm 0.200$ & $0.480 \pm 0.078$ & $30.247 \pm 0.090$  & 1.000 \\
SN1994ae & $32.210 \pm 0.050$ & $-0.418 \pm 0.202$ & $0.375 \pm 0.084$ & $31.952 \pm 0.088$  & 0.996 \\
\addlinespace[6pt]
\multicolumn{6}{@{}l}{\textit{Hubble flow}} \\
2001cp & 0.021950 & $-0.791 \pm 0.720$ & $0.040 \pm 0.055$ & $34.979 \pm 0.163$  & 0.444 \\
2001G & 0.017394 & $-0.295 \pm 0.451$ & $0.079 \pm 0.075$ & $34.185 \pm 0.102$ &  0.664 \\
2001V & 0.015557 & $-1.043 \pm 0.195$ & $0.134 \pm 0.070$ & $33.813 \pm 0.078$ &1.000 \\
2002de & 0.024631 & $-0.233 \pm 0.757$ & $0.459 \pm 0.111$ & $35.342 \pm 0.110$ & 0.872 \\
2002he & 0.024984 & $1.371 \pm 0.232$ & $0.226 \pm 0.083$ & $35.125 \pm 0.105$ &  0.860 \\
\bottomrule
\end{tabular}

    \label{tab:bayesn_sample_fits}
\end{table*}

%% file: tables/table5_selection.tex
\begin{table*}[p]\centering
\caption{Calibrator and Hubble-flow sample selection. The calibrator parent sample comprises 31 SNe with TRGB distances. The Hubble-flow parent counts distinct SN identifiers across Foundation, CSP and CfA. All three fitters use heliocentric redshifts for sample selection and Manticore flow-corrected redshifts in the distance likelihood. The upper limit is 0.06 for Foundation and 0.03 for CSP and CfA. An SN with several survey entries is counted once per fitter. For SALT2 and SNooPy, at least one error floor must pass all fit cuts through the indicated row. BayeSN uses the eligible fit with the highest $p_{\rm PPC}$.  Pre-maximum coverage requires observations on or before fitted maximum in at least two bands.}\label{tab:sample_selection_filters}
\begingroup\small\setlength{\tabcolsep}{6pt}\renewcommand{\arraystretch}{1.03}
\begin{tabular*}{\linewidth}{@{}l@{\extracolsep{\fill}}rrrr@{}}\hline
 & \multicolumn{2}{c}{Calibrators} & \multicolumn{2}{c}{Hubble flow} \\
\cline{2-3}\cline{4-5}
Selection criterion & Cut & Remaining & Cut & Remaining \\\hline
\textbf{Common selection} &  &  &  &  \\
Parent sample &  & 31 &  & 566 \\
Peculiar-SN and manual exclusions & 0 & 31 & 32 & 534 \\
$z_{\rm hel}\geq0.015$ & \ldots & 31 & 69 & 465 \\
$z_{\rm hel}\leq z_{\max}$ & \ldots & 31 & 170 & 295 \\
\hline
\textbf{SALT2} after common selection &  & 31 &  & 295 \\
$N_{\rm dof}\geq1$ & 0 & 31 & 7 & 288 \\
$|\chi^2_\nu-1|\leq3\sqrt{2/\nu}$ & 1 & 30 & 14 & 274 \\
$\sigma(x_1)<2$ & 0 & 30 & 1 & 273 \\
$\sigma(t_0)<2$ days & 0 & 30 & 4 & 269 \\
$-3\leq x_1\leq3$ & 0 & 30 & 4 & 265 \\
$-0.3\leq c\leq0.3$ & 2 & 28 & 15 & 250 \\
Milky Way $E(B-V)\leq0.25$ mag & 0 & 28 & 3 & 247 \\
Pre-maximum coverage & 1 & 27 & 90 & 157 \\
Chauvenet rejection (final sample) & 0 & \textbf{27} & 4 & \textbf{153} \\
\hline
\textbf{BayeSN} after common selection &  & 31 &  & 295 \\
At least one passing fit with $0.01<p_{\rm PPC}\leq1$ & 3 & 28 & 57 & 238 \\
$\widehat R_{\max}<1.1$ & 0 & 28 & 1 & 237 \\
$A_V\leq0.90$ mag & 1 & 27 & 11 & 226 \\
$-3\leq\theta\leq3$ & 0 & 27 & 2 & 224 \\
Pre-maximum coverage & 0 & 27 & 59 & 165 \\
Chauvenet rejection (final sample) & 0 & \textbf{27} & 4 & \textbf{161} \\
\hline
\textbf{SNooPy} after common selection &  & 31 &  & 295 \\
Saved fit with the required passbands & 0 & 31 & 2 & 293 \\
Usable fit with $\chi^2_\nu\leq1+3\sqrt{2/\nu}$ & 1 & 30 & 29 & 264 \\
Pre-maximum coverage & 2 & 28 & 101 & 163 \\
$0.5<s_{BV}<1.2$ & 2 & 26 & 30 & 133 \\
$B_{\max}-V_{\max}\leq0.30$ mag & 2 & 24 & 7 & 126 \\
Chauvenet rejection (final sample) & 0 & \textbf{24} & 4 & \textbf{122} \\
\hline\end{tabular*}\par\smallskip
\begin{minipage}{\linewidth}\footnotesize
\end{minipage}\endgroup\end{table*}

%% file: tables/prior_cosmofit.tex
\begin{table}[t!]
\centering
\caption{Prior on the inference of parameters in the cosmology fit described in Section~\ref{sec:infer_h0}.}
\begin{tabular}{|c|c|}
\hline
Parameter & Prior \\
\hline
$H_0$ & [0, 150]\\
$M$ & [-35, 35]\\
$\alpha$ & [0, 2]\\
$\beta$ & [0, 10] \\
$\Delta$ & [-1, 1] \\
$\sigma_{\rm int}$ & [0, 1]\\
\hline
\end{tabular}
\label{tab:prior_cosmo}
\end{table}

%% file: tables/analysis_systematics_withtrgbOff.tex
\begin{table*}[t]
\centering
\caption{Summary of SN-distance-ladder systematic variants, grouped by
category as described in Section 5. The fiducial reference is the
SALT2/SF11/BVR/prePeak/Manticore case; $|\Delta H_0|$ is the absolute median
shift relative to it. F and nF denote Foundation and non-Foundation
Hubble-flow redshift ceilings. We report $\alpha$, $\beta$, $\Delta_M$, and
$\sigma_{\rm int}$ for SALT2, and the $P^N$ coefficients and $R_V$ for SNooPy.}
\label{tab:h0_variants}

\begingroup
\footnotesize
\setlength{\tabcolsep}{0.1pt}
\renewcommand{\arraystretch}{.93}
\begin{tabular*}{\textwidth}{|l|l|l|c|c|c|c|c|c|c|c|r|r|}
\hline
Case & SED &
\shortstack{$z_{\min}$;\\$z_{\max,\rm F}/z_{\max,\rm nF}$} &
$\lambda$ set & MW map & $H_0\pm\sigma_{68}$ &
$|\Delta H_0|$ & $\alpha/P^N$ & $\beta/R_V$ & $\Delta_M$ &
$\sigma_{\rm int}$ & $N_{\rm cal}$ & $N_{\rm HF}$ \\
\hline
\multicolumn{13}{l}{\textbf{Fiducial}} \\
Fiducial & SALT2 & $\,0.06/0.03$ & no-$i$ & SF11 &
$68.65\pm0.98$ & $0.00$ & $0.158\pm0.013$ & $2.834\pm0.144$ &
$-0.102\pm0.029$ & $0.115\pm0.013$ & 27 & 153 \\
\hline
\multicolumn{13}{l}{\textbf{Fitter}} \\
SALT3 & SALT3 & $\,0.06/0.03$ & no-$i$ & SF11 &
$69.08\pm1.18$ & $0.43$ & $0.131\pm0.015$ & $2.476\pm0.147$ &
$-0.126\pm0.031$ & $0.148\pm0.012$ & 24 & 147 \\
Dove & Dovekie & $\,0.06/0.03$ & no-$i$ & SF11 &
$68.74\pm1.20$ & $0.09$ & $0.152\pm0.014$ & $2.396\pm0.146$ &
$-0.113\pm0.031$ & $0.153\pm0.012$ & 24 & 145 \\
SNooPy-BVRest & $\ldots$ & $\,0.06/0.03$ & no-$i$ & SF11 &
$66.99\pm1.04$ & $1.65$ &
\shortstack{$-0.816\pm0.135$\\$1.575\pm0.488$} &
$2.763\pm0.159$ & $-0.123\pm0.033$ & $0.129\pm0.013$ & 24 & 122 \\
BayeSN\tablenotemark{a} & BayeSN & $\,0.06/0.03$ & no-$i$ & SF11 &
$69.10\pm0.98$ & $0.45$ & $\ldots$ & $\ldots$ & -0.084 $\pm 0.025$ &
$0.094\pm0.016$ & 27 & 161 \\
\hline
\multicolumn{13}{l}{\textbf{Analysis}} \\
No-ZP & SALT2 & $\,0.06/0.03$ & no-$i$ & SF11 &
$68.29\pm0.95$ & $0.36$ & $0.161\pm0.013$ & $2.816\pm0.137$ &
$-0.114\pm0.027$ & $0.113\pm0.012$ & 28 & 154 \\
Planck-MW & SALT2 & $\,0.06/0.03$ & no-$i$ & Planck &
$68.26\pm1.01$ & $0.39$ & $0.165\pm0.013$ & $2.824\pm0.134$ &
$-0.130\pm0.028$ & $0.120\pm0.012$ & 27 & 153 \\
with-$i$ & SALT2 & $\,0.06/0.03$ & with-$i$ & SF11 &
$68.62\pm0.98$ & $0.03$ & $0.166\pm0.012$ & $2.778\pm0.127$ &
$-0.115\pm0.027$ & $0.112\pm0.012$ & 27 & 152 \\
Broken-Alpha & SALT2 & $\,0.06/0.03$ & no-$i$ & SF11 &
$68.90\pm0.96$ & $0.25$ &
\shortstack{$0.195\pm0.021$\\$0.094\pm0.031$} &
$2.820\pm0.139$ & $-0.100\pm0.028$ & $0.113\pm0.012$ & 27 & 153 \\
SALT3-with-$i$ & SALT3 & $\,0.06/0.03$ & with-$i$ & SF11 &
$68.76\pm1.19$ & $0.11$ & $0.123\pm0.016$ & $2.653\pm0.149$ &
$-0.086\pm0.031$ & $0.143\pm0.012$ & 21 & 129 \\
Dove-with-$i$ & Dovekie & $\,0.06/0.03$ & with-$i$ & SF11 &
$68.37\pm1.12$ & $0.27$ & $0.140\pm0.013$ & $2.454\pm0.138$ &
$-0.091\pm0.030$ & $0.136\pm0.012$ & 22 & 133 \\
Local $g-z$\tablenotemark{b} & SALT2 & $\,0.06/0.03$ & no-$i$ & SF11 &
$69.00\pm1.28$ & $0.35$ & $0.155\pm0.014$ & $2.968\pm0.159$ &
$-0.097\pm0.029$ & $0.118\pm0.014$ & 17 & 147 \\
\hline
\multicolumn{13}{l}{\textbf{Sample}} \\
$x_1$-high & SALT2 & $\,0.06/0.03$ & no-$i$ & SF11 &
$69.43\pm1.41$ & $0.78$ & $0.113\pm0.039$ & $2.594\pm0.204$ &
$-0.101\pm0.034$ & $0.115\pm0.017$ & 11 & 76 \\
$x_1$-low & SALT2 & $\,0.06/0.03$ & no-$i$ & SF11 &
$68.79\pm1.30$ & $0.15$ & $0.202\pm0.027$ & $3.073\pm0.194$ &
$-0.110\pm0.048$ & $0.109\pm0.020$ & 16 & 77 \\
$c$-high & SALT2 & $\,0.06/0.03$ & no-$i$ & SF11 &
$67.43\pm1.59$ & $1.21$ & $0.174\pm0.020$ & $3.125\pm0.327$ &
$-0.154\pm0.046$ & $0.132\pm0.020$ & 13 & 81 \\
$c$-low & SALT2 & $\,0.06/0.03$ & no-$i$ & SF11 &
$69.33\pm1.12$ & $0.68$ & $0.140\pm0.015$ & $2.809\pm0.364$ &
$-0.061\pm0.034$ & $0.077\pm0.023$ & 14 & 72 \\
$x_1$-high & SALT3 & $\,0.06/0.03$ & no-$i$ & SF11 &
$69.76\pm1.61$ & $1.12$ & $0.092\pm0.040$ & $2.395\pm0.222$ &
$-0.096\pm0.036$ & $0.143\pm0.016$ & 12 & 78 \\
$x_1$-low & SALT3 & $;\,0.06/0.03$ & no-$i$ & SF11 &
$68.41\pm1.84$ & $0.23$ & $0.156\pm0.042$ & $2.558\pm0.214$ &
$-0.199\pm0.059$ & $0.158\pm0.018$ & 12 & 69 \\
$c$-high & SALT3 & $\,0.06/0.03$ & no-$i$ & SF11 &
$68.37\pm1.61$ & $0.28$ & $0.128\pm0.023$ & $2.952\pm0.310$ &
$-0.160\pm0.046$ & $0.161\pm0.016$ & 15 & 88 \\
$c$-low & SALT3 & $\,0.06/0.03$ & no-$i$ & SF11 &
$69.55\pm1.64$ & $0.90$ & $0.135\pm0.019$ & $2.336\pm0.495$ &
$-0.104\pm0.043$ & $0.124\pm0.018$ & 9 & 59 \\
$x_1$-high & Dovekie & $\,0.06/0.03$ & no-$i$ & SF11 &
$70.03\pm1.60$ & $1.38$ & $0.100\pm0.036$ & $2.295\pm0.212$ &
$-0.087\pm0.035$ & $0.139\pm0.015$ & 11 & 77 \\
$x_1$-low & Dovekie & $\,0.06/0.03$ & no-$i$ & SF11 &
$67.05\pm1.91$ & $1.59$ & $0.141\pm0.040$ & $2.466\pm0.215$ &
$-0.156\pm0.060$ & $0.175\pm0.020$ & 13 & 68 \\
$c$-high & Dovekie & $\,0.06/0.03$ & no-$i$ & SF11 &
$68.06\pm1.73$ & $0.59$ & $0.148\pm0.020$ & $2.575\pm0.357$ &
$-0.121\pm0.048$ & $0.175\pm0.017$ & 15 & 85 \\
$c$-low & Dovekie & $\,0.06/0.03$ & no-$i$ & SF11 &
$69.81\pm1.66$ & $1.16$ & $0.155\pm0.019$ & $1.913\pm0.452$ &
$-0.102\pm0.044$ & $0.121\pm0.018$ & 9 & 60 \\
All-matched & SALT2 & $\,0.06/0.03$ & no-$i$ & SF11 &
$68.96\pm0.99$ & $0.31$ & $0.154\pm0.015$ & $2.724\pm0.169$ &
$-0.116\pm0.030$ & $0.114\pm0.014$ & 27 & 127 \\
good-$x_1$ & SALT2 & $\,0.06/0.03$ & no-$i$ & SF11 &
$68.66\pm1.03$ & $0.02$ & $0.162\pm0.014$ & $2.818\pm0.144$ &
$-0.109\pm0.030$ & $0.115\pm0.013$ & 27 & 147 \\
No91T & SALT2 & $\,0.06/0.03$ & no-$i$ & SF11 &
$68.83\pm0.97$ & $0.18$ & $0.154\pm0.013$ & $2.879\pm0.143$ &
$-0.108\pm0.028$ & $0.106\pm0.014$ & 26 & 144 \\
Foundation & SALT2 & $\,0.06/--$ & no-$i$ & SF11 &
$69.08\pm1.05$ & $0.44$ & $0.153\pm0.017$ & $2.680\pm0.165$ &
$-0.127\pm0.033$ & $0.115\pm0.015$ & 27 & 102 \\
CSPDR3 & SALT2 & $\,--/0.03$ & no-$i$ & SF11 &
$67.50\pm1.31$ & $1.15$ & $0.176\pm0.023$ & $2.736\pm0.227$ &
$-0.140\pm0.055$ & $0.109\pm0.020$ & 27 & 25 \\
CfA3+CfA4 & SALT2 & $\,--/0.03$ & no-$i$ & SF11 &
$67.62\pm1.44$ & $1.03$ & $0.159\pm0.025$ & $2.409\pm0.274$ &
$-0.128\pm0.057$ & $0.134\pm0.022$ & 27 & 26 \\
NoNonCCD & SALT2 & $\,0.06/0.03$ & no-$i$ & SF11 &
$68.93\pm1.01$ & $0.29$ & $0.159\pm0.013$ & $2.849\pm0.140$ &
$-0.101\pm0.028$ & $0.114\pm0.013$ & 24 & 153 \\
$z_{\rm low}$ & SALT2 & $\,0.055/0.025$ & no-$i$ & SF11 &
$68.75\pm0.98$ & $0.11$ & $0.167\pm0.013$ & $2.707\pm0.147$ &
$-0.134\pm0.029$ & $0.111\pm0.014$ & 27 & 133 \\
$z_{\rm high}$ & SALT2 & $\,0.065/0.035$ & no-$i$ & SF11 &
$68.37\pm0.96$ & $0.27$ & $0.152\pm0.012$ & $2.872\pm0.129$ &
$-0.099\pm0.027$ & $0.118\pm0.012$ & 27 & 171 \\
\hline
\multicolumn{13}{l}{\textbf{PV}} \\
2M++ & SALT2 & $\,0.06/0.03$ & no-$i$ & SF11 &
$69.12\pm0.98$ & $0.48$ & $0.161\pm0.013$ & $2.783\pm0.136$ &
$-0.098\pm0.028$ & $0.112\pm0.012$ & 27 & 153 \\
No-PV & SALT2 & $\,0.06/0.03$ & no-$i$ & SF11 &
$68.60\pm0.95$ & $0.05$ & $0.163\pm0.012$ & $2.821\pm0.134$ &
$-0.101\pm0.027$ & $0.107\pm0.012$ & 27 & 153 \\
\hline
\end{tabular*}
\endgroup

\tablenotetext{a}{BayeSN does not have an explicit standardisation, so there are no coefficients to report.}
\tablenotetext{b}{Local colour replaces host mass; $\Delta_M$ denotes the colour-step coefficient here. The saved threshold is $g-z=1.1264$ mag.}
\end{table*}

%% file: tables/summary_sys_categories.tex
\begin{table}[]
    \centering
        \caption{Summary of the systematic uncertainty from the different groupings evaluated in section~\ref{sec:infer_h0}.}

    \begin{tabular}{|c|c|}
    \hline
     Category    &  Systematic Error \\
     & (${\rm km s^{-1} Mpc^{-1}}$)\\
\hline
     Fitter    & 0.79 \\
    Analysis Variant     &  0.28 \\
    Sample  Selection   & 0.81 \\
    Peculiar Velocity      & 0.33 \\
    \hline
    Total & 1.21 \\
    \hline 
    \end{tabular}
        \label{tab:sys_summary}

\end{table}

%% file: tables/table_matchedliterature_H0.tex
\begin{table*}[t]
\centering
\caption{Distance-ladder fits on the SH0ES overlap and comparison with Planck and SH0ES. Fit uncertainties are half the central 68\% interval. Each $H_0$ is followed by its uncertainty including the local SN systematic
of 1.21 in quadrature.  The Cepheid-centre swap retains the local fit's per-object distance
errors. The Pantheon+ fit uses its released standardized magnitudes and STAT+SYS covariance.}
\label{tab:h0-shoes-overlap}
\setlength{\tabcolsep}{1pt}
\renewcommand{\arraystretch}{1.14}
\begin{tabular}{|c|c|c|c|}
\hline
Assumption (\(N_{\rm cal}/N_{\rm HF}\)) & $H_0$ (km\,s\(^{-1}\)\,Mpc\(^{-1}\)) & $\sigma$ from Planck & $\sigma$ from SH0ES  \\
\hline
Fiducial TRGB, local SALT2 (27/153) & $68.65\pm1.97\;$ & 0.61  & 1.97  \\
SH0ES calibrators only, TRGB, local SALT2 (16/153) & $70.37\pm2.00$ & 1.44 & 1.18 \\
SH0ES both rungs, TRGB, local SALT2 (16/57) & $70.86\pm2.10$ & 1.60 & 0.93 \\
Same, Cepheid distance centres, local SALT2 (16/57) & $71.45\pm1.67$ & 2.32  & 0.81  \\
Same, Cepheid distance centres, Pantheon+ $m_B^{\rm corr}$ and covariance (16/57) & $72.05\pm1.90$ & 2.36 & 0.46 \\
\hline
\end{tabular}
\par\smallskip
\begin{minipage}{\linewidth}\footnotesize

\textit{Notes.} 

Fits restricted to both SH0ES rungs use the same 16 calibrators and 57 Hubble-flow SNe.
Adding the local SN term to that row is illustrative because it can overlap with the released systematics.
\par
Deviations use the uncertainty with the local SN systematic.
We use $\sigma=|H_0-H_{0,\rm ref}|/(\sigma_{H_0}^2+\sigma_{\rm ref}^2)^{1/2}$ with
$67.4\pm0.5$ for Planck (base $\Lambda$CDM, Planck Collaboration 2020) and
$73.04\pm1.04$ for SH0ES (Riess et al.\ 2022). We add the quoted uncertainties in quadrature. For comparisons with SH0ES, the resulting $\sigma$ values are approximate because the analyses share some of the same data.
\end{minipage}

\end{table*}

%% file: tables/filters_final.tex
\begin{table*}
\centering
\caption{Passbands used in the light-curve fits. Calibrators with identical passband sets are grouped; Hubble-flow objects are grouped by survey and instrument family.}
\label{tab:lightcurve_filters}
\fontsize{6.8}{7.5}\selectfont
\setlength{\tabcolsep}{2pt}
\renewcommand{\arraystretch}{0.94}
\begin{tabular}{|c|c|c|c|}
\hline
\parbox[t]{0.20\textwidth}{\vspace{0pt}\raggedright SN/sample\par}
 & \parbox[t]{0.36\textwidth}{\vspace{0pt}\raggedright Filters fitted\par}
 & \parbox[t]{0.30\textwidth}{\vspace{0pt}\raggedright ZP system\par}
 & \parbox[t]{0.07\textwidth}{\vspace{0pt}\centering Refs.\par} \\
\hline
\multicolumn{4}{|l|}{\textit{Calibrators}} \\
\hline
\parbox[t]{0.20\textwidth}{\vspace{0pt}\raggedright ASASSN-14lp\par} & \parbox[t]{0.36\textwidth}{\vspace{0pt}\raggedright \texttt{CSP-g}, \texttt{CSP-i}, \texttt{CSP-r}\par} & \parbox[t]{0.30\textwidth}{\vspace{0pt}\raggedright AB: \texttt{CSP-g}, \texttt{CSP-i}, \texttt{CSP-r}.\par} & \parbox[t]{0.07\textwidth}{\vspace{0pt}\centering 1\par} \\
\parbox[t]{0.20\textwidth}{\vspace{0pt}\raggedright SN1980N, SN1989B, SN1990N, SN1991T, SN1994ae, SN1994D, SN1995al, SN1998aq, SN2001el, SN2002fk, SN2011fe\par} & \parbox[t]{0.36\textwidth}{\vspace{0pt}\raggedright \texttt{Bs}, \texttt{Is}, \texttt{Rs}, \texttt{Vs}\par} & \parbox[t]{0.30\textwidth}{\vspace{0pt}\raggedright Vega: \texttt{Bs}, \texttt{Is}, \texttt{Rs}, \texttt{Vs}.\par} & \parbox[t]{0.07\textwidth}{\vspace{0pt}\centering 2--12\par} \\
\parbox[t]{0.20\textwidth}{\vspace{0pt}\raggedright SN1981B, SN1981D\par} & \parbox[t]{0.36\textwidth}{\vspace{0pt}\raggedright \texttt{Bs}, \texttt{Vs}\par} & \parbox[t]{0.30\textwidth}{\vspace{0pt}\raggedright Vega: \texttt{Bs}, \texttt{Vs}.\par} & \parbox[t]{0.07\textwidth}{\vspace{0pt}\centering 3, 13--14\par} \\
\parbox[t]{0.20\textwidth}{\vspace{0pt}\raggedright SN1998bu\par} & \parbox[t]{0.36\textwidth}{\vspace{0pt}\raggedright \texttt{B4sh}, \texttt{V4sh} , \texttt{I4sh}\par} & \parbox[t]{0.30\textwidth}{\vspace{0pt}\raggedright Vega: \texttt{B4sh}, \texttt{V4sh}, \texttt{I4sh}.\par} & \parbox[t]{0.07\textwidth}{\vspace{0pt}\centering 17--18\par} \\
\parbox[t]{0.20\textwidth}{\vspace{0pt}\raggedright SN2005df\par} & \parbox[t]{0.36\textwidth}{\vspace{0pt}\raggedright \texttt{B}, \texttt{V}, \texttt{R}, \texttt{I}, \par} & \parbox[t]{0.30\textwidth}{\vspace{0pt}\raggedright Vega: \texttt{B}, \texttt{V}, \texttt{R}, \texttt{I}, .\par} & \parbox[t]{0.07\textwidth}{\vspace{0pt}\centering 15\par} \\
\parbox[t]{0.20\textwidth}{\vspace{0pt}\raggedright SN2006dd\par} & \parbox[t]{0.36\textwidth}{\vspace{0pt}\raggedright \texttt{B\_AND}, \texttt{CSP-B}, \texttt{CSP-g}, \texttt{CSP-V}, \texttt{V\_AND} , \texttt{CSP-r}, \texttt{CSP-i}, \texttt{I\_AND}, \texttt{R\_AND}, \texttt{V\_AND}\par} & \parbox[t]{0.30\textwidth}{\vspace{0pt}\raggedright AB: \texttt{CSP-g}, \texttt{CSP-i}, \texttt{CSP-r}; Vega: \texttt{B\_AND}, \texttt{CSP-B}, \texttt{CSP-V}, \texttt{I\_AND}, \texttt{R\_AND}, \texttt{V\_AND}.\par} & \parbox[t]{0.07\textwidth}{\vspace{0pt}\centering 19\par} \\
\parbox[t]{0.20\textwidth}{\vspace{0pt}\raggedright SN2007af, SN2007on, SN2007sr, SN2011iv\par} & \parbox[t]{0.36\textwidth}{\vspace{0pt}\raggedright \texttt{CSP-B}, \texttt{CSP-g}, \texttt{CSP-i}, \texttt{CSP-r}, \texttt{CSP-V}\par} & \parbox[t]{0.30\textwidth}{\vspace{0pt}\raggedright AB: \texttt{CSP-g}, \texttt{CSP-i}, \texttt{CSP-r}; Vega: \texttt{CSP-B}, \texttt{CSP-V}.\par} & \parbox[t]{0.07\textwidth}{\vspace{0pt}\centering 20--22\par} \\
\parbox[t]{0.20\textwidth}{\vspace{0pt}\raggedright SN2011by, SN2013dy\par} & \parbox[t]{0.36\textwidth}{\vspace{0pt}\raggedright \texttt{KAIT4-E}, \texttt{KAIT4-F}, \texttt{KAIT4-G}, \texttt{KAIT4-H}, \texttt{nickel2-M}, \texttt{nickel2-N}, \texttt{nickel2-O}, \texttt{nickel2-P}\par} & \parbox[t]{0.30\textwidth}{\vspace{0pt}\raggedright Vega: \texttt{KAIT4-E}, \texttt{KAIT4-F}, \texttt{KAIT4-G}, \texttt{KAIT4-H}, \texttt{nickel2-M}, \texttt{nickel2-N}, \texttt{nickel2-O}, \texttt{nickel2-P}.\par} & \parbox[t]{0.07\textwidth}{\vspace{0pt}\centering 23--25\par} \\
\parbox[t]{0.20\textwidth}{\vspace{0pt}\raggedright SN2012cg\par} & \parbox[t]{0.36\textwidth}{\vspace{0pt}\raggedright \texttt{Bk2}, \texttt{ik2}, \texttt{rk2}, \texttt{Vk2}, \par} & \parbox[t]{0.30\textwidth}{\vspace{0pt}\raggedright AB: \texttt{ik2}, \texttt{rk2}; Vega: \texttt{Bk2}, \texttt{Vk2},.\par} & \parbox[t]{0.07\textwidth}{\vspace{0pt}\centering 26\par} \\
\parbox[t]{0.20\textwidth}{\vspace{0pt}\raggedright SN2012fr, SN2015F, SN2017cbv\par} & \parbox[t]{0.36\textwidth}{\vspace{0pt}\raggedright \texttt{CSP-B}, \texttt{CSP-g}, \texttt{CSP-i}, \texttt{CSP-n}, \texttt{CSP-r}\par} & \parbox[t]{0.30\textwidth}{\vspace{0pt}\raggedright AB: \texttt{CSP-g}, \texttt{CSP-i}, \texttt{CSP-r}; Vega: \texttt{CSP-B}, \texttt{CSP-n}.\par} & \parbox[t]{0.07\textwidth}{\vspace{0pt}\centering 27--29\par} \\
\parbox[t]{0.20\textwidth}{\vspace{0pt}\raggedright SN2013aa\par} & \parbox[t]{0.36\textwidth}{\vspace{0pt}\raggedright \texttt{CSP-B}, \texttt{CSP-n}, \texttt{CSP-r}, \texttt{CSP-i}\par} & \parbox[t]{0.30\textwidth}{\vspace{0pt}\raggedright AB: \texttt{CSP-r}, ; Vega: \texttt{CSP-B}, \texttt{CSP-n}.\par} & \parbox[t]{0.07\textwidth}{\vspace{0pt}\centering 29\par} \\
\parbox[t]{0.20\textwidth}{\vspace{0pt}\raggedright SN2020nlb\par} & \parbox[t]{0.36\textwidth}{\vspace{0pt}\raggedright \texttt{NLB\_B}, \texttt{NLB\_g}, \texttt{NLB\_V}, \texttt{NLB\_r}, \texttt{NLB\_i}\par},  & \parbox[t]{0.30\textwidth}{\vspace{0pt}\raggedright AB: \texttt{NLB\_g}, \texttt{NLB\_r}, \texttt{NLB\_i}; Vega: \texttt{NLB\_B}, \texttt{NLB\_V}.\par} & \parbox[t]{0.07\textwidth}{\vspace{0pt}\centering 30\par} \\
\parbox[t]{0.20\textwidth}{\vspace{0pt}\raggedright SN2020nvb, SN2021pit\par} & \parbox[t]{0.36\textwidth}{\vspace{0pt}\raggedright \texttt{UVOT-B}, \texttt{UVOT-V}\par} & \parbox[t]{0.30\textwidth}{\vspace{0pt}\raggedright Vega: \texttt{UVOT-B}, \texttt{UVOT-V}.\par} & \parbox[t]{0.07\textwidth}{\vspace{0pt}\centering 31 \par} \\
\parbox[t]{0.20\textwidth}{\vspace{0pt}\raggedright SN2021J\par} & \parbox[t]{0.36\textwidth}{\vspace{0pt}\raggedright \texttt{gfound}, \texttt{rfound}, \texttt{ifound}\par} & \parbox[t]{0.30\textwidth}{\vspace{0pt}\raggedright AB: \texttt{gfound}, \texttt{rfound}, \texttt{ifound}.\par} & \parbox[t]{0.07\textwidth}{\vspace{0pt}\centering 32 \par} \\
\parbox[t]{0.20\textwidth}{\vspace{0pt}\raggedright SN2021rhu\par} & \parbox[t]{0.36\textwidth}{\vspace{0pt}\raggedright \texttt{ztfg},  \texttt{ztfr}, \texttt{ztfi}\par} & \parbox[t]{0.30\textwidth}{\vspace{0pt}\raggedright AB: \texttt{ztfg}, \texttt{ztfr}, \texttt{ztfi} .\par} & \parbox[t]{0.07\textwidth}{\vspace{0pt}\centering 33 \par} \\
\hline
\multicolumn{4}{|l|}{\textit{Hubble flow}} \\
\hline
\parbox[t]{0.20\textwidth}{\vspace{0pt}\raggedright Foundation ($N=225$)\par} & \parbox[t]{0.36\textwidth}{\vspace{0pt}\raggedright \texttt{gfound}, \texttt{ifound}, \texttt{rfound}\par} & \parbox[t]{0.30\textwidth}{\vspace{0pt}\raggedright AB: \texttt{gfound}, \texttt{ifound}, \texttt{rfound}.\par} & \parbox[t]{0.07\textwidth}{\vspace{0pt}\centering 34--35\par} \\
\parbox[t]{0.20\textwidth}{\vspace{0pt}\raggedright CSPDR3 ($N=135$)\par} & \parbox[t]{0.36\textwidth}{\vspace{0pt}\raggedright \texttt{CSP-B}, \texttt{CSP-g}, \texttt{CSP-i}, \texttt{CSP-m}, \texttt{CSP-n}, \texttt{CSP-r}\par} & \parbox[t]{0.30\textwidth}{\vspace{0pt}\raggedright AB: \texttt{CSP-g}, \texttt{CSP-i}, \texttt{CSP-r}; Vega: \texttt{CSP-B}, \texttt{CSP-m}, \texttt{CSP-n}.\par} & \parbox[t]{0.07\textwidth}{\vspace{0pt}\centering 36\par} \\
\parbox[t]{0.20\textwidth}{\vspace{0pt}\raggedright CfA3 4Shooter ($N=65$)\par} & \parbox[t]{0.36\textwidth}{\vspace{0pt}\raggedright \texttt{B4sh}, \texttt{V4sh}, , \texttt{r4sh}, \texttt{i4sh}\par} & \parbox[t]{0.30\textwidth}{\vspace{0pt}\raggedright AB: \texttt{r4sh}, \texttt{i4sh}; Vega: \texttt{B4sh}, \texttt{V4sh}.\par} & \parbox[t]{0.07\textwidth}{\vspace{0pt}\centering 17\par} \\
\parbox[t]{0.20\textwidth}{\vspace{0pt}\raggedright CfA3 KeplerCam ($N=121$)\par} & \parbox[t]{0.36\textwidth}{\vspace{0pt}\raggedright \texttt{Bk1}, \texttt{Vk1}, \texttt{rk1}, \texttt{ik1}, \par} & \parbox[t]{0.30\textwidth}{\vspace{0pt}\raggedright Vega: \texttt{Bk1}, \texttt{Vk1}, AB: \texttt{rk1}, \texttt{ik1}.\par} & \parbox[t]{0.07\textwidth}{\vspace{0pt}\centering 17\par} \\
\parbox[t]{0.20\textwidth}{\vspace{0pt}\raggedright CfA4 phase 1 ($N=75$)\par} & \parbox[t]{0.36\textwidth}{\vspace{0pt}\raggedright \texttt{cfa4-B1}, \texttt{cfa4-V1}, \texttt{cfa4-r1}, \texttt{cfa4-i1}\par} & \parbox[t]{0.30\textwidth}{\vspace{0pt}\raggedright AB: \texttt{cfa4-r1}, \texttt{cfa4-i1}; Vega: \texttt{cfa4-B1}, \texttt{cfa4-V1}.\par} & \parbox[t]{0.07\textwidth}{\vspace{0pt}\centering 37\par} \\
\parbox[t]{0.20\textwidth}{\vspace{0pt}\raggedright CfA4 phase 2 ($N=19$)\par} & \parbox[t]{0.36\textwidth}{\vspace{0pt}\raggedright \texttt{cfa4-B2}, \texttt{cfa4-V2}, \texttt{cfa4-r2}, \texttt{cfa4-i2}\par} & \parbox[t]{0.30\textwidth}{\vspace{0pt}\raggedright AB: \texttt{cfa4-r2}, \texttt{cfa4-i2}; Vega:\texttt{cfa4-B2}, \texttt{cfa4-V2}.\par} & \parbox[t]{0.07\textwidth}{\vspace{0pt}\centering 37\par} \\
\hline
\end{tabular}
\begin{minipage}{0.97\textwidth}\fontsize{6.3}{7.0}\selectfont \textit{References.} (1) \citet{Shappee2016}; (2) \citet{Hamuy1991}; (3) \citet{Elias1981}; (4) \citet{Wells1994}; (5) \citet{Riess2005}; (6) \citet{Richmond1995}; (7) \citet{Riess1999}; (8) \citet{Krisciunas2003}; (9) \citet{Silverman2012}; (10) \citet{Cartier2014}; (11) \citet{Richmond2012}; (12) \citet{Matheson2012}; (13) \citet{Tsvetkov1982}; (14) \citet{Walker1982}; (15) \citet{2010ApJ...721.1627M}; (16) \citet{Jha1999}; (17) \citet{Hicken2009}; (18) \citet{Krisciunas2017SN2005df}; (19) \citet{Stritzinger2010}; (20) \citet{Stritzinger2011}; (21) \citet{Gall2018}; (22) \citet{Schweizer2008}; (23) \citet{Ganeshalingam2010}; (24) \citet{Pan2015}; (25) \citet{Stahl2019LOSS}; (26) \citet{Marion2016}; (27) \citet{Contreras2018}; (28) \citet{Cartier2017}; (29) \citet{Burns2020}; (30) \citet{Williams2024}; (31) \citet{Brown2014SOUSA} (32) \citet{2023ApJS..266....9A}; (32) \citet{Dhawan2022};  (34) \citet{Foley2018}; (35) \citet{Jones2019}; (36) \citet{Krisciunas2017}; (37) \citet{Hicken2012}.\par \textit{SN2006dd:} Both CSP and ANDICAM data are present. \textit{SN2020nlb:} LT/IO:O curves are from SVO; NOT/Schmidt points use the same named standard set locally.   \textit{CSPDR3 ($N=135$):} $m,n,o$ denote the three Swope $V$ passbands. \textit{CfA3 KeplerCam ($N=121$):} The photometry is offset from the natural to standard system with offsets to Vega for Bk1,Vk1 and to AB for rk1, ik1.  SN1980N, SN1981B, SN1981D, SN1989B, SN1990N, SN1991T, SN1994ae, SN1994D, SN1995al, SN1998aq, SN2001el, SN2002fk, SN2011fe are all defined on the reference system of Vega. If we use the zeropoint corrections from \citet{2005PASP..117..810S}, i.e. $Bs = -0.0208$, $Vs=-0.0204$, $Rs=-0.0422$ mag we find that $H_0$ is lowered by 0.76 \kmsmpc. 
For Dovekie, filters modified in \citet{Popovic2025} were used. Entries precede light-curve-quality and cosmology cuts, so $N$ is not the final cosmology sample size.\end{minipage}
\end{table*}

%% file: tables/systematic_compress_stat.tex
\begin{table}[h]
    \centering
        \caption{The reported SN systematic for different compression statistics within the groups of variants. We note that picking only the median RMS could artificially reduce the uncertainty - e.g. by adding effects with small differences - and picking the maximum in each category could be too conservative. Hence, we pick the category based rms terms in quadrature.}

    \begin{tabular}{|c|c|}
    \hline
    Compression statistic	& SN systematic  \\
    & (\kmsmpc) \\
    \hline 
{\bf unweighted RMS}	& {\bf 1.21}\\
mean absolute shift (no categories) & 0.57 \\
weighted category RMS & 	1.26 \\
weighted category standard deviation & 0.95 \\

population-aware excess-split metric & 	1.33 \\
Global Max & 1.65 \\
Category Max & 2.37 \\
\hline
    \end{tabular}
    \label{tab:compress_sys}
\end{table}